\pdfoutput=1
\documentclass[12pt]{spieman}

\usepackage{amsmath,amsfonts,amssymb}
\usepackage{array}
\usepackage{graphicx}
\usepackage{tabularx}
\usepackage[section]{placeins}
\usepackage{textcomp}

\title{Ground calibration and flight evaluation of a metal 3D-printed pre-collimator for stray light suppression on FOXSI-4}
\author[a,b]{Yoshiaki Sato}
\author[b,a]{Noriyuki Narukage}
\author[c]{Hayato Inuzuka}
\author[c]{Futoshi Yoshimura}
\author[d]{Juan Camilo Buitrago-Casas}
\author[e]{Kazuki Ampuku}
\author[e]{Yusuke Yoshida}
\author[e]{Ikuyuki Mitsuishi}
\author[f]{Wayne H. Baumgartner}
\author[g]{Nicholas E. Thomas}
\author[g]{Stephen D. Bongiorno}
\author[h]{Lindsay Glesener}
\affil[a]{Department of Astronomical Science, The Graduate University for Advanced Studies, SOKENDAI, 2-21-1 Osawa, Mitaka, Tokyo 181-8588, Japan}
\affil[b]{National Astronomical Observatory of Japan, 2-21-1 Osawa, Mitaka, Tokyo 181-8588, Japan}
\affil[c]{Toray Precision Co., Ltd., 1-1-40 Oe, Otsu-shi, Shiga 520-2141, Japan}
\affil[d]{Space Sciences Laboratory, University of California, Berkeley, 7 Gauss Way, Berkeley, CA 94720, USA}
\affil[e]{Nagoya University, Furo-cho, Chikusa-ku, Nagoya, Aichi 464-8601, Japan}
\affil[f]{U.S. Naval Research Laboratory, Code 7655, 4555 Overlook Ave. SW, Washington, DC 20375, USA}
\affil[g]{NASA Marshall Space Flight Center, Space Science Office, ZP12, Huntsville, AL 35812, USA}
\affil[h]{University of Minnesota, School of Physics and Astronomy, 116 Church St. SE, Minneapolis, MN 55455, USA}

\begin{document} 
\maketitle

\begin{abstract}
In focusing X-ray telescopes, stray light from bright off-axis sources can contaminate faint targets. To suppress stray light, the Focusing Optics X-ray Solar Imager-4 (FOXSI-4) sounding rocket carried a metal 3D-printed honeycomb pre-collimator. Preflight ground calibration yielded an effective on-axis transmission of 40\% and an effective cutoff angle of 12.2~arcmin. Two flight pointings placed the solar X-ray sources, including a flare, at different off-axis angles, producing distinct single-bounce ghost-ray patterns. Ray-tracing simulations incorporating the ground-calibrated pre-collimator model reproduced the observed ghost-ray patterns and the spatial variation in detected X-ray photon count-rate ratios between the two pointings more closely than simulations without the pre-collimator. Together with the ground-calibrated angular transmission, this flight comparison provides experimental evidence for angle-dependent ghost-ray suppression by metal 3D-printed pre-collimators in focusing solar X-ray telescopes.
\end{abstract}

\keywords{X-ray optics, metal 3D-printed pre-collimator, stray light suppression, focusing optics, sounding rocket}

{\noindent \footnotesize\textbf{*}Yoshiaki Sato,  \linkable{yoshiaki.sato@grad.nao.ac.jp} }

\section{Introduction}
\label{sect:intro}

Focusing optics have improved observational sensitivity in high-energy astrophysics. A Wolter-I telescope focuses X-rays through two reflections at grazing incidence, first from a paraboloidal mirror segment and then from a hyperboloidal segment \cite{wolter_spiegelsysteme_1952}. Off-axis X-rays can also reach the detector outside the nominal two-reflection focusing path and produce stray light. Photons that undergo only a single reflection form the ghost-ray component of this stray light \cite{buitrago-casas_use_2020,madsen_observational_2017}. Capturing faint structures alongside bright X-ray sources therefore requires both high throughput and effective suppression of unfocused stray light.

X-ray observations are essential for studying particle acceleration and plasma heating on the Sun, particularly in flares \cite{aschwanden_particle_2002,benz_flare_2017,fletcher_solar_2024}. Many key targets are faint sources next to much brighter emission. In flares, faint coronal hard X-ray (HXR) sources appear alongside bright chromospheric footpoints that can dominate the dynamic range \cite{krucker_first_2014}. In non-flaring active regions (localized regions of strong magnetic fields where flares occur), HXR emission from nanoflare-heated plasma is likewise weak compared with the emission from cooler plasma in the same region \cite{ishikawa_detection_2017}.

Observing these faint targets is particularly challenging because the Sun is an extended source. Its half-degree angular diameter is much larger than that of most astrophysical targets for focusing X-ray telescopes, so bright flares and active regions elsewhere within the solar limb can illuminate the optics off axis. Their unfocused ghost rays can therefore contaminate much fainter focused emission in the field of view.

Solar HXR imaging began with indirect modulation techniques, such as the Yohkoh Hard X-ray Telescope (HXT) and the Reuven Ramaty High Energy Solar Spectroscopic Imager (RHESSI) \cite{kosugi_hxt_1992,zehnder_rhessi_2003}. These methods enabled imaging spectroscopy, but reconstruction artifacts near bright compact sources often limited the usable dynamic range. The Focusing Optics X-ray Solar Imager (FOXSI) sounding rocket series was developed to apply direct focusing optics to solar HXR observations, significantly improving sensitivity and imaging dynamic range for faint sources \cite{krucker_focusing_2011,krucker_first_2014,buitrago-casas_use_2020}. Earlier FOXSI flights primarily targeted high-energy plasma in the non-flaring corona, and FOXSI-3 introduced complementary metal-oxide-semiconductor (CMOS) detectors and entrance collimators that block off-axis photons upstream before they enter the mirror module and form ghost rays. FOXSI-4 then extended the program to planned flare observations, where bright flare emission imposed more stringent collimator requirements for the soft X-ray telescopes.

The FOXSI-4 payload comprised seven X-ray telescopes with direct focusing optics. Two were soft X-ray telescopes equipped with CMOS detectors and pre-collimators for ghost-ray suppression. The unit analyzed here used a pre-collimator paired with the high-resolution two-shell optic produced at NASA Marshall Space Flight Center (MSFC) \cite{bongiorno_assembly_2023}, whereas the other used a high-resolution single-shell optic produced by Nagoya University and a different pre-collimator design. We refer to the former assembly as the Marshall soft X-ray telescope. The Nagoya unit followed a different calibration path and is outside the scope of this paper.

Grazing-incidence X-ray missions control stray light in different ways depending on their optical configuration, such as upstream blade pre-collimators on Astro-E2/Suzaku \cite{mori_pre-collimator_2005} and focal-plane aperture stops on NuSTAR \cite{madsen_observational_2017}. For FOXSI-4, however, the pre-collimator had to meet its optical requirements within the limited length and mass envelope of a sounding rocket. Suppressing off-axis X-rays beyond about 13~arcmin while maintaining a high open area ratio (OAR) motivated a honeycomb design with many narrow, high-aspect-ratio channels (Section~\ref{sect:design}). Conventional machining struggles to fabricate such long, thin-walled, narrow channels.

To fabricate these channels, we developed a metal 3D-printed pre-collimator. Toray Precision Co., Ltd. produced the fine honeycomb structure through precision metal additive manufacturing followed by machining and finishing. Building on the initial development and ground-evaluation framework reported in our earlier SPIE proceedings paper \cite{sato_precollimator_2024}, this paper presents the finalized ground calibration of the flown Marshall soft X-ray telescope and evaluates its ghost-ray suppression performance in flight. Section~\ref{sect:design} describes the design basis and nominal specifications. Section~\ref{sect:methodology} details the ground calibration before flight and its results. Section~\ref{sect:flight_performance} evaluates the stray light suppression performance in flight. Finally, Section~\ref{sect:summary} summarizes the results and conclusions.

\section{Stray Light Suppression: Concept and Design}
\label{sect:design}

\subsection{Principle of Ghost Ray Reduction}
\label{sect:ghost_ray_principle}
\begin{figure}[htbp]
    \centering
    \includegraphics[width=\textwidth]{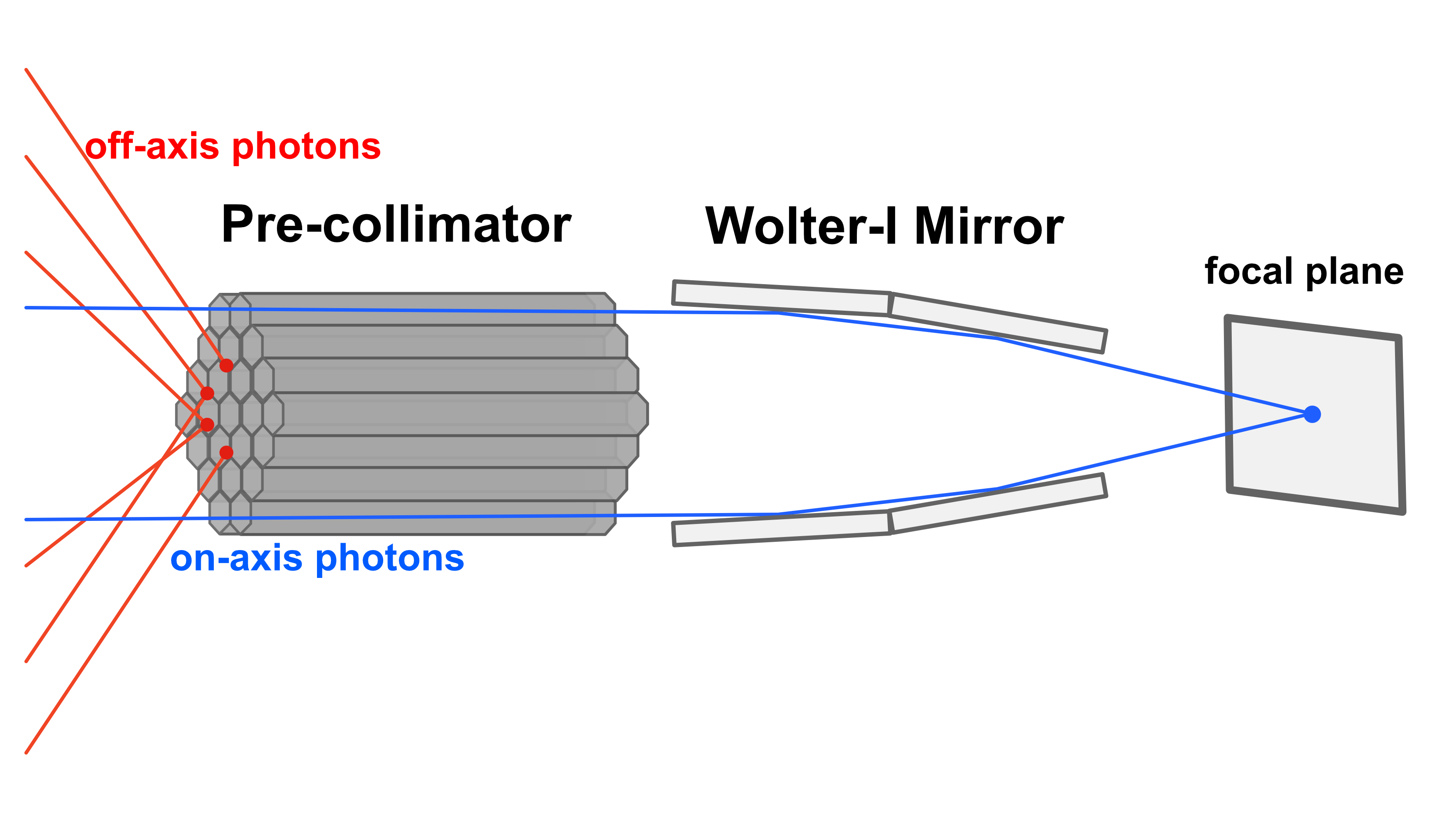}
    \caption{Conceptual schematic of ghost-ray suppression by the FOXSI-4 honeycomb pre-collimator. On-axis X-rays pass through the honeycomb cells to the focal plane via the focusing optics, while X-rays incident at large off-axis angles are blocked by the cell walls before entering the mirror module.}
    \label{fig:ghost_ray_suppression_concept}
\end{figure}

For the FOXSI pre-collimator, the key design task is to block off-axis X-rays before they enter the mirror module and form ghost rays (Figure~\ref{fig:ghost_ray_suppression_concept}). A single collimating tube covering the telescope aperture would need to be impractically long to reject rays at the required off-axis angle. The adopted design instead divides the entrance aperture into many long, narrow channels. Each channel acts as a local collimating tube, blocking X-rays incident at large off-axis angles. A honeycomb geometry is well suited to this requirement because hexagonal cells tile the aperture efficiently with shared walls, preserving collecting area while providing shielding and stiffness in a compact structure \cite{buitrago-casas_use_2020}. The cutoff angle of the honeycomb cells is determined primarily by their aspect ratio, defined here as the cell length divided by the cell aperture. A higher aspect ratio gives a smaller cutoff angle and blocks off-axis rays closer to the optical axis.

\begin{figure}[htbp]
    \centering
    \includegraphics[width=0.78\textwidth]{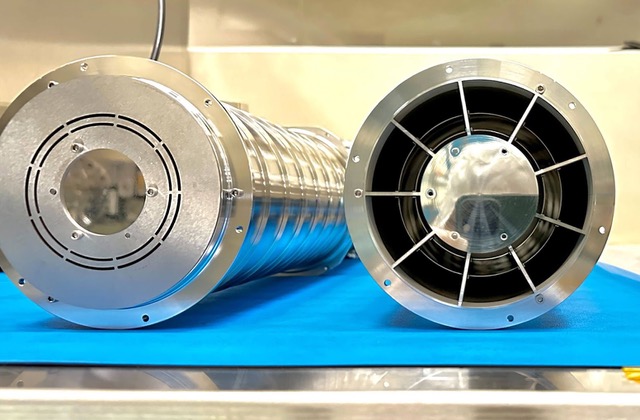}
    \caption{Front (entrance) views of a pair of two-shell MSFC mirror modules flown on FOXSI-4. Left: a module used in a hard X-ray telescope without a pre-collimator, fitted with a front blocker plate with two concentric annular openings to suppress ghost rays. Right: the Marshall soft X-ray telescope analyzed here before installation of the honeycomb pre-collimator, showing the central circular front blocker for the innermost mirror shell and the radial spokes supporting the shells. Photo credit: FOXSI Team.}
    \label{fig:mirror_module_blockers}
\end{figure}

In addition to the honeycomb pre-collimator, the Marshall soft X-ray telescope carried front and rear circular blockers for the innermost mirror shell, as in earlier FOXSI optics \cite{buitrago-casas_use_2020}. These circular blockers shield the central region inside the annular honeycomb against straight-through and ghost rays, while the surrounding honeycomb channels limit the incidence angles of X-rays entering the mirror aperture. Figure~\ref{fig:mirror_module_blockers} compares the entrance of a two-shell MSFC mirror module used in a FOXSI-4 hard X-ray telescope without a pre-collimator (left) with that of the Marshall soft X-ray telescope before pre-collimator installation (right). Without a pre-collimator, the hard X-ray module uses a front blocker plate with two concentric annular openings to restrict ghost rays, whereas the soft X-ray module leaves the surrounding entrance open for the honeycomb.

\subsection{Optical and Mechanical Design Requirements}
\label{sect:mechanical_design}
The primary optical requirement was to reject singly reflected ghost rays near the smallest off-axis angles relevant to the FOXSI optics. Earlier studies of ghost rays for the FOXSI-3 10-shell rocket optic showed that ghost rays begin to enter the detector field of view near 13~arcmin and are dominated by the innermost shells \cite{buitrago-casas_use_2020}. The two-shell MSFC optic corresponds to Shells 8 and 10 of the 10-shell FOXSI optics configuration \cite{bongiorno_assembly_2023,christe_foxsi-optics-sim_2019}. Because Shell 10 sets the smallest ghost-ray onset angle, we adopted 13~arcmin as a conservative cutoff-angle reference for the honeycomb cells \cite{sato_precollimator_2024}.

For a cell length $L$ and a hexagonal aperture diameter $D_{\text{hex}}$ measured from corner to corner, rays incident at angles above $\theta_{\text{hex}}\equiv\arctan(D_{\text{hex}}/L)$ are geometrically blocked by the cell walls. The launch vehicle envelope limited the cell length to about 190~mm, so meeting this 13~arcmin cutoff required reducing the aperture from approximately 1~mm in FOXSI-3 to $D_{\text{hex}}=0.700$~mm \cite{buitrago-casas_use_2020,sato_precollimator_2024}. Together with the adopted $L=189$~mm, this aperture gives a nominal cutoff angle of $\theta_{\text{hex}}=12.7$~arcmin for the hexagonal geometry.

A second optical requirement was a minimum on-axis transmission of 40\%, adopted for two reasons. First, it maintains the throughput achieved by the FOXSI-3 pre-collimator \cite{sato_precollimator_2024}. Second, it limits the increase in relative Poisson uncertainty in the source counts to a factor of $1/\sqrt{0.4}\simeq1.6$, expressed as $(\sigma_N/N)_{40\%}/(\sigma_N/N)_{100\%}$. Here $N$ is the expected source photon count, $\sigma_N$ is its Poisson standard deviation, and 100\% denotes an unobstructed aperture for the same source and exposure time. Maintaining high photon counts is important because counting statistics limit the precision of plasma temperature and emission measure inferred from X-ray spectra over short timescales, such as the $\sim$10~s Alfv\'en timescale of rapid coronal evolution \cite{shibata_magara_2011}. Longer integration can recover counts for steady sources, but only at the expense of temporal resolution.

Beyond these optical requirements, the launch vehicle imposed mechanical constraints. The collimator had to survive vibration and shock while using thin metal walls that maintain a high OAR and shield X-rays. Although 40\% was the minimum transmission requirement, we set a nominal geometric OAR of 60\% as the design and manufacturing target to achieve higher throughput within the mechanical, shielding, and fabrication constraints. Together, the ghost-ray cutoff, on-axis transmission requirement, and launch constraints define the FOXSI-4 collimator specifications summarized in Table~\ref{tab:specs_comparison}.

\subsection{Fabrication and Nominal Design Specifications}
\label{sect:manufactured_specs}
We adopted a honeycomb structure made of a titanium alloy (Ti-6Al-4V) to combine high stiffness, high OAR, and effective X-ray shielding. It was fabricated by metal 3D printing, which selectively melts metal powder layer by layer with a laser to form the hollow cell structure as a single integrated part \cite{sato_precollimator_2024}. Forming narrow channels while maintaining clear openings along their full length places high demands on fabrication accuracy. The resulting flight unit passed the FOXSI-4 vibration qualification.

\begin{figure}[htbp]
    \centering
    \includegraphics[width=\textwidth]{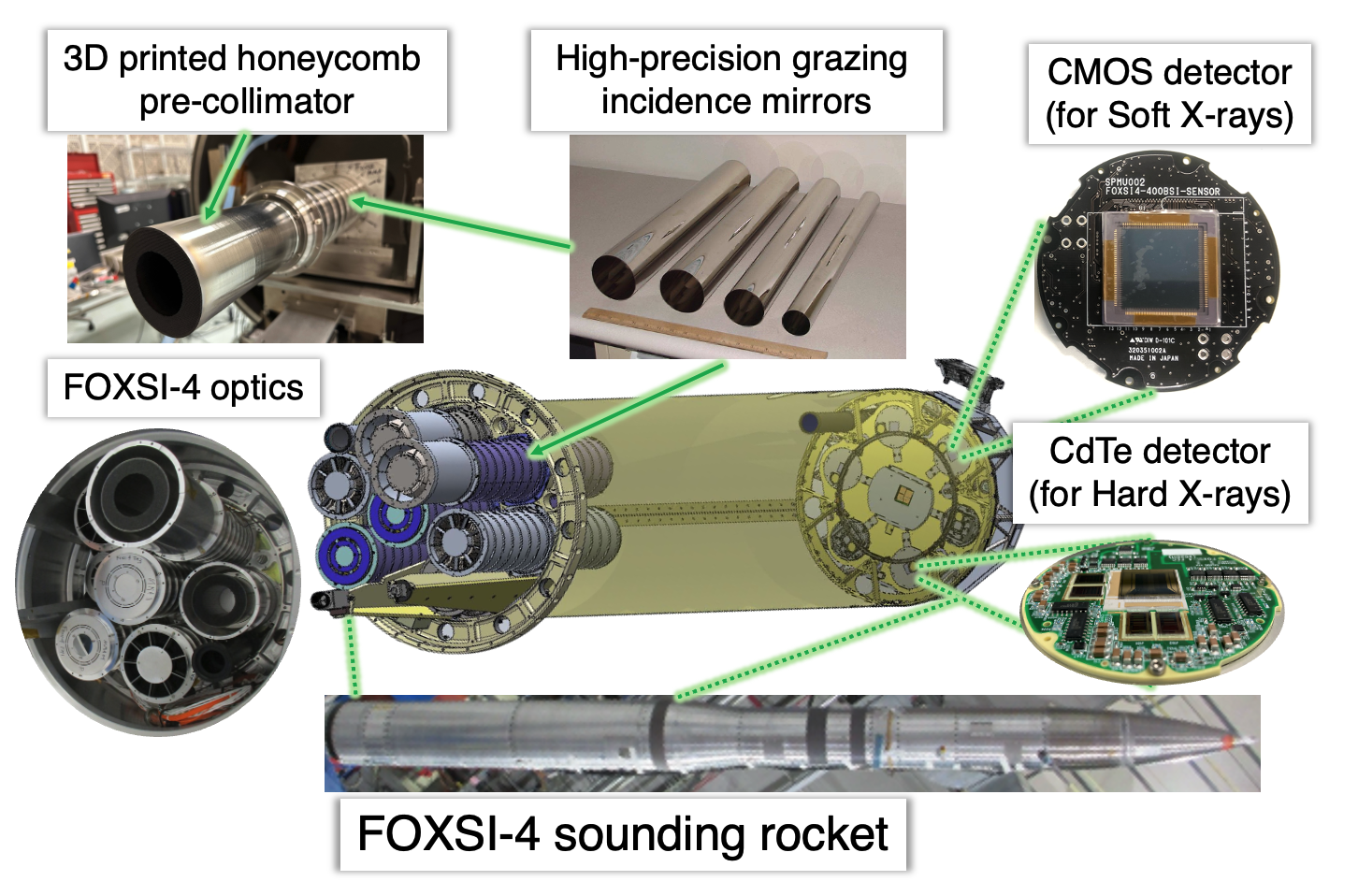}
    \caption{Overview of the FOXSI-4 optical train. Shown from left to right are the honeycomb pre-collimator, the mirror module operating at grazing incidence, and the focal plane detectors (CMOS and cadmium telluride, CdTe). Center payload rendering courtesy of Hunter Kanniainen.}
    \label{fig:foxsi4_optics}
\end{figure}

\begin{figure}[htbp]
    \centering
    \includegraphics[width=0.94\textwidth]{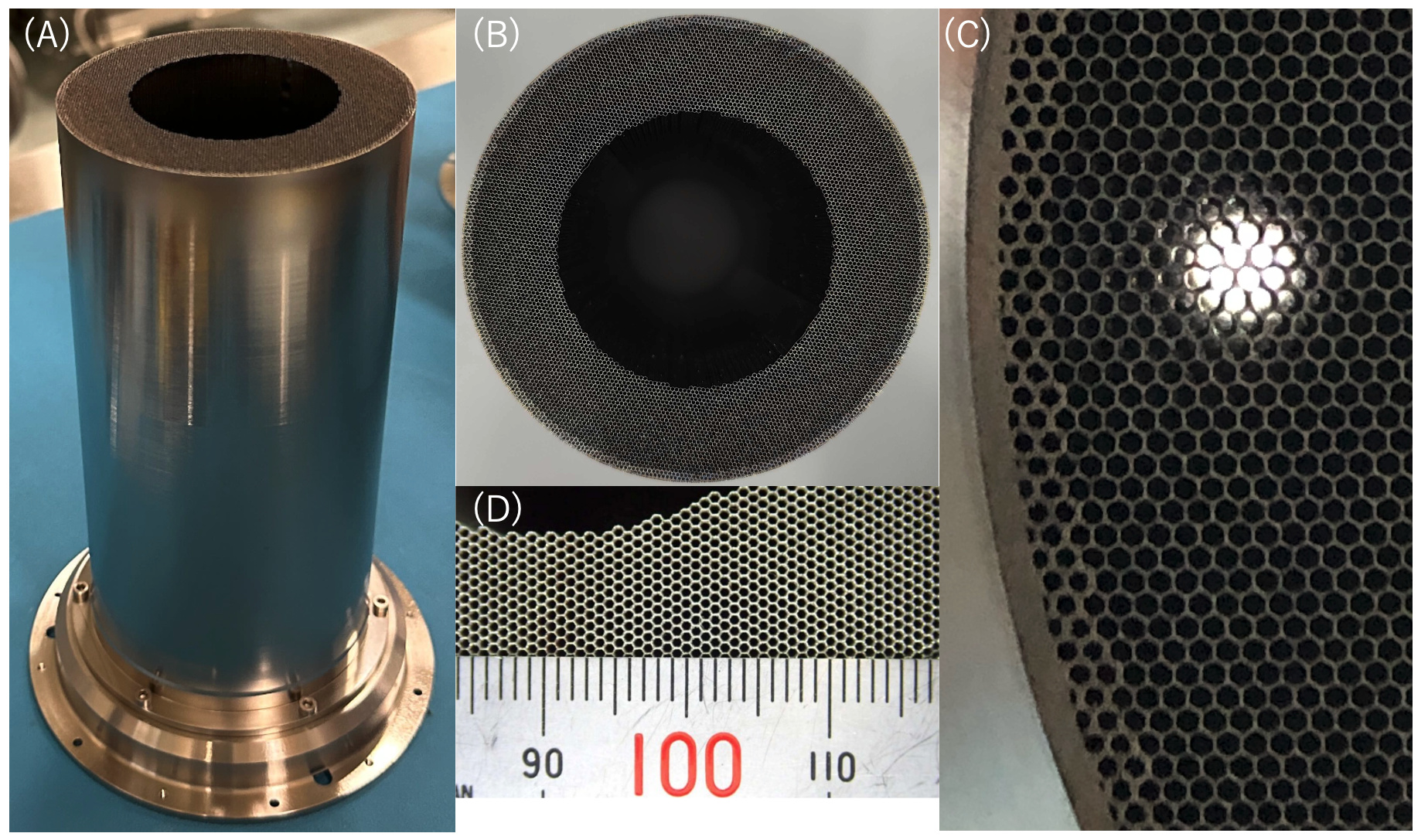}
    \caption{Photographs of the FOXSI-4 pre-collimator flight model for the Marshall soft X-ray telescope. (A) Overall view. (B) Front view. (C) Magnified view of the honeycomb aperture pattern. (D) Magnified view with an attached ruler (unit: mm).}
    \label{fig:flight_model}
\end{figure}

In the payload, the pre-collimator is positioned immediately in front of the mirror module (Figure~\ref{fig:foxsi4_optics}); Figure~\ref{fig:flight_model} shows the flight model for this soft X-ray telescope (A, B) and magnified views of its honeycomb cells (C, D). The nominal cells combine a 0.700~mm diameter with a shared wall thickness of 180~\textmu m (90~\textmu m per cell), yielding a geometric OAR of approximately 60\%. For the 5.9--6.7~keV Fe-K$\alpha$ band used in the ground calibration, NIST titanium attenuation coefficients imply transmission below $2\times10^{-6}$ through a single 90~\textmu m wall and below $4\times10^{-12}$ through the full 180~\textmu m shared wall \cite{hubbell_tables_1995}. Leakage through the walls is therefore negligible compared with the geometric aperture transmission.

\begin{table}[htbp]
\centering
\caption{Optical and mechanical requirements and design values for the pre-collimator.}
\label{tab:specs_comparison}
\small
\begin{tabularx}{\linewidth}{@{}>{\raggedright\arraybackslash}p{0.24\linewidth}>{\raggedright\arraybackslash}X>{\raggedright\arraybackslash}p{0.22\linewidth}@{}}
\hline
Item & Requirement and rationale & Nominal design value \\ \hline
Cutoff angle $\theta_{\text{hex}}$ & $\le 13$~arcmin to suppress off-axis ghost rays & 12.7~arcmin \\
Cell length $L$ & Launch vehicle envelope constraint: $\lesssim 190$~mm & 189~mm \\
Cell aperture $D_{\text{hex}}$ & Diameter required to achieve $\theta_{\text{hex}}$ at the adopted length & 0.700~mm \\
On-axis transmission & $\ge 40\%$ (rationale in Section~\ref{sect:mechanical_design}) & $60\%$ geometric OAR \\ \hline
\end{tabularx}
\end{table}

\section{Ground Calibration Before Flight}
\label{sect:methodology}

We performed ground calibration of the flight pre-collimator mounted on the mirror module to verify that the assembled telescope met the optical requirements for FOXSI-4. From these measurements, we determined the effective cutoff angle $\theta_{\text{eff}}$, the effective on-axis transmission $T_0$, and the angular alignment between the mirror and pre-collimator axes.

\subsection{Ground Calibration Setup and Scan Pattern}
\label{sect:marshall_experiment}
\begin{figure}[htbp]
    \centering
    \includegraphics[width=\textwidth]{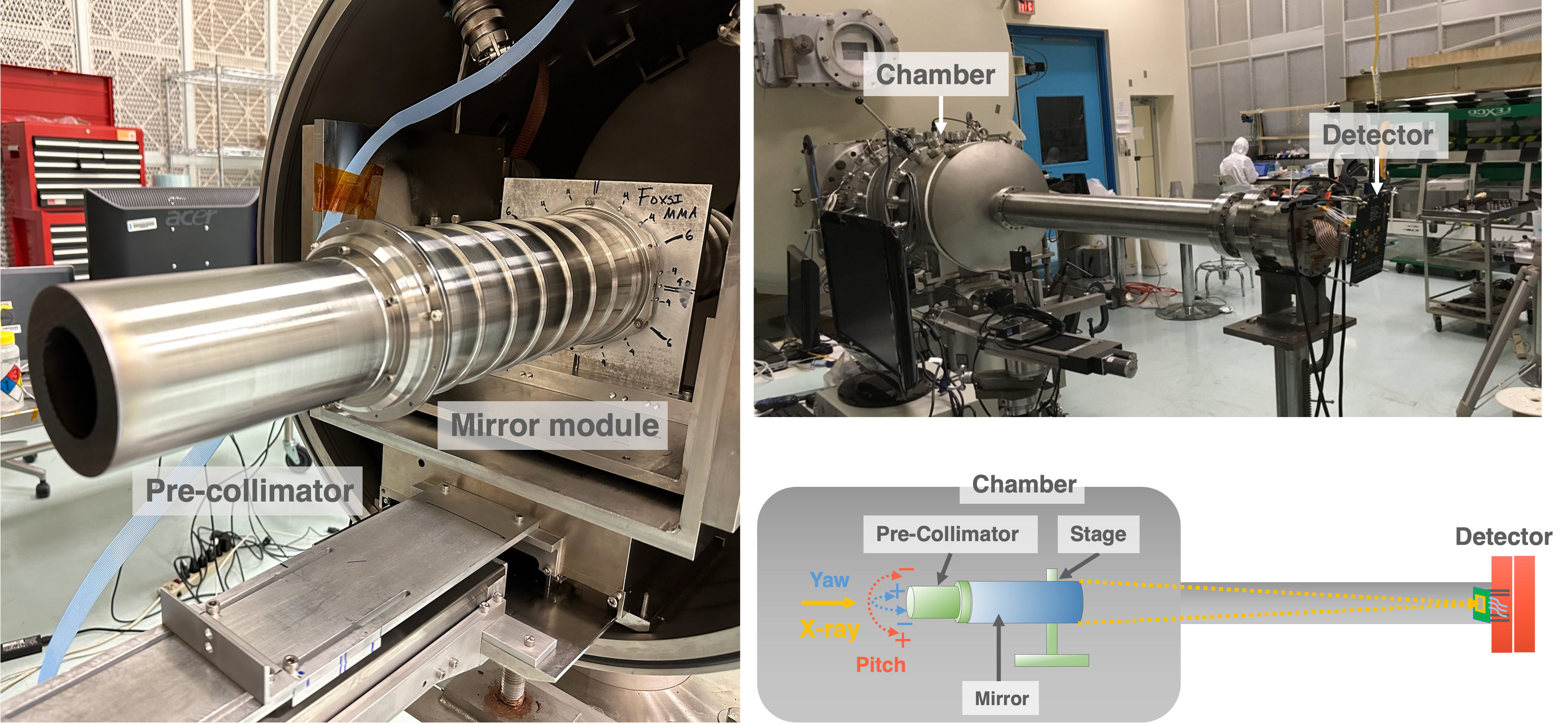}
    \caption{Ground evaluation setup at the Stray Light Test Facility at MSFC. Left: pre-collimator installed on the Marshall soft X-ray telescope mirror module in the chamber. Upper right: test chamber and downstream detector end of the 100~m beamline. Lower right: schematic of the test geometry including the pre-collimator, mirror, Pitch/Yaw stage, and detector at the 2048~mm detector distance used for this setup.}
    \label{fig:slf_setup_installed}
\end{figure}

We evaluated the soft X-ray telescope assembly at the Stray Light Test Facility at MSFC from June 2 to 7, 2023. The facility was used because its 100~m beamline provides a nearly parallel X-ray beam suitable for measurements at the telescope scale. The 0.700~mm cell aperture subtends only 1.4~arcsec at 100~m, which is well below the 13~arcmin design reference.
Figure~\ref{fig:slf_setup_installed} summarizes the chamber setup and the installed pre-collimator/mirror assembly.

We used an iron-target X-ray source and a silicon drift detector (SDD), with spectra recorded using a Pocket Multi-Channel Analyzer (PMCA). The detector was positioned 2048~mm from the mirror module. All spectra analyzed here were taken at a tube voltage of 25.05~kV and a current of 0.30~mA. No additional filter was used to suppress continuum X-rays, and the beam passed through Be windows at the source, the chamber exit, and the SDD entrance. Alignment was controlled using Pitch $P$ and Yaw $Y$ stages, with both angles expressed in arcmin.

To separate the pre-collimator transmission from the mirror response, we acquired two datasets: a mirror-only scan on June 4, 2023, and a mirror+pre-collimator scan on June 7, 2023. The mirror-only scan sampled nine positions in a Pitch/Yaw cross ($\pm 4$~arcmin in 2~arcmin steps) plus a second on-axis spectrum, yielding 10 spectra in total. The mirror+pre-collimator scan sampled 25 positions: 17 along the Pitch and Yaw axes (from $-6$ to $+10$~arcmin in 2~arcmin steps, sharing the origin) and eight additional positions with both coordinates nonzero. Standard scan positions used 60~s exposures, whereas the long on-axis reference spectra in both configurations used 1200~s exposures.

Count rates were extracted from the Fe-K$\alpha$ band, as both datasets show a clear 6.4~keV line. We integrated the PMCA counts over 5.9--6.7~keV and subtracted the background estimated by linearly interpolating the mean counts per channel in the 5.0--5.4~keV and 7.25--7.65~keV sidebands. The upper sideband avoids the Fe-K$\beta$ line at 7.06~keV. Representative on-axis spectra are shown in Appendix~\ref{sect:appendix_spectra}.

Besides the small beam divergence, spatial and temporal variations in beam intensity can affect the measured count rates. We aligned and monitored the beam with an Amptek SDD on each beamline operation day. Earlier measurements showed spatial intensity variations below 1\% over regions about 1~m in size and temporal variations of about 1\% or less after source warm-up. As a repeatability check, the two on-axis measurements at the beginning and end of the mirror-only scan differed in count rate by 0.4\%. The treatment of counting uncertainties and additional scatter is described in Appendix~\ref{sect:appendix_error_estimation}.

\subsection{2D Alignment and Effective Transmission Model}
\label{sect:analysis_model}
The analysis used two measured count-rate datasets: the mirror-only scan, denoted $I_m$, and the mirror+\allowbreak{}pre-collimator scan, denoted $I_c$. Superscripts $\mathrm{mir}$ and $\mathrm{comb}$ refer to the mirror-only and mirror+\allowbreak{}pre-collimator scans, respectively. Since these two scans were acquired at different Pitch/Yaw coordinates, the pre-collimator transmission could not be obtained as a ratio at matched scan positions, $I_c/I_m$. First, we fitted the mirror-only data $I_m$ to determine the two-dimensional mirror-response profile and its optical axis $(P_{\rm m}^{\rm mir},Y_{\rm m}^{\rm mir})$. Next, holding the mirror-response shape fixed, we fitted the product of the mirror response and the pre-collimator transmission model to $I_c$. This second fit yields the on-axis transmission $T_0$, the effective cutoff angle $\theta_{\text{eff}}$, and both the mirror optical axis $(P_{\rm m}^{\rm comb},Y_{\rm m}^{\rm comb})$ and the pre-collimator optical axis $(P_{\rm c}^{\rm comb},Y_{\rm c}^{\rm comb})$ in the combined-scan coordinates.

For the mirror-only scan, the measured count rate can be represented as
\begin{equation}
I_m(P, Y) =
I_{0,m}\,R_{\text{mirror}}(P, Y; P_{\rm m}^{\rm mir}, Y_{\rm m}^{\rm mir}, W_m, \eta_m).
\label{eq:mirror_only_model}
\end{equation}
Here $I_{0,m}$ represents the incident X-ray intensity scale for the mirror-only scan, and $R_{\text{mirror}}$ is the relative angular response of the mirror module in the ground calibration setup.

The mirror response is modeled by a 2D Pseudo-Voigt profile. For scan $s\in\{\mathrm{mir},\mathrm{comb}\}$, the radial distance from its mirror optical axis is $r = \sqrt{(P-P_{\rm m}^{s})^2 + (Y-Y_{\rm m}^{s})^2}$. The relative profile is defined as
\begin{equation}
R_{\text{mirror}}(r; W_m, \eta_m) = (1-\eta_m) \exp\left(-\frac{r^2}{2\sigma_{\mathrm{G}}^2}\right) + \eta_m \frac{1}{1 + (r/\gamma)^2},
\label{eq:mirror_model}
\end{equation}
where $W_m$ is the full width at half maximum (FWHM) and $\eta_m$ ($0 \le \eta_m \le 1$) is the Lorentzian fraction. The width parameters are $\sigma_{\mathrm{G}} = W_m / (2\sqrt{2\ln 2})$ and $\gamma = W_m/2$.

For the mirror+pre-collimator scan, the measured count rate can be represented as
\begin{equation}
\begin{aligned}
I_c(P, Y) = {}&
I_{0,c}\,R_{\text{mirror}}(P, Y; P_{\rm m}^{\rm comb}, Y_{\rm m}^{\rm comb}, W_m, \eta_m) \\
& \times T_{\text{collimator}}(P, Y; C_{\text{norm}}, P_{\rm c}^{\rm comb}, Y_{\rm c}^{\rm comb}, r_{\text{in}}, r_{\text{out}}).
\end{aligned}
\label{eq:collimator_installed_model}
\end{equation}
The mirror-only and mirror+pre-collimator scans were acquired on separate days, and each optical axis is expressed in the Pitch/Yaw coordinates of its own scan. In the mirror-only scan, $(P_{\rm m}^{\rm mir},Y_{\rm m}^{\rm mir})$ is the mirror optical axis, defined as the direction at which the mirror angular response $R_{\text{mirror}}$ is maximized. In the combined scan, $(P_{\rm c}^{\rm comb},Y_{\rm c}^{\rm comb})$ is the pre-collimator optical axis, defined as the direction of maximum transmission of $T_{\text{collimator}}$, whereas $(P_{\rm m}^{\rm comb},Y_{\rm m}^{\rm comb})$ is the mirror optical axis of $R_{\text{mirror}}$ in the combined-scan coordinates (with $W_m$ and $\eta_m$ fixed to the mirror-only best fit). To account for any shift in the scan coordinate reference between the two measurements, we fit both axis positions as free parameters rather than fixing $(P_{\rm m}^{\rm comb},Y_{\rm m}^{\rm comb})$ to $(P_{\rm m}^{\rm mir},Y_{\rm m}^{\rm mir})$. As a result, $(P_{\rm m}^{\rm comb},Y_{\rm m}^{\rm comb})$ is determined jointly with $T_{\text{collimator}}$ from the combined dataset and can differ from $(P_{\rm m}^{\rm mir},Y_{\rm m}^{\rm mir})$. We use the mirror-only amplitude as the reference, $I_{0,c}=I_{0,m}$, and include the relative intensity scale between the two measurements in $C_{\text{norm}}$.

To estimate $T_{\text{collimator}}$, we model each honeycomb cell as an equivalent cylinder whose circular aperture represents the open cross section of the hexagonal opening. In the fit, this simple analytic model uses equivalent-circle entrance and exit radii $r_{\text{in}}$ and $r_{\text{out}}$ and a pre-collimator optical axis $(P_{\rm c}^{\rm comb},Y_{\rm c}^{\rm comb})$. We fitted the two radii independently with a common upper bound of 0.365~mm, half the maximum cell diagonal (730~\textmu m) measured on a cut sample. Allowing $r_{\text{in}}$ and $r_{\text{out}}$ to differ accounts for aperture variations along the channels, such as a fabrication-induced taper, without modeling the detailed wall shape.

In the ground calibration, we did not align the hexagonal cells to a specific orientation relative to the (Pitch, Yaw) scan axes. Across both extreme cell orientations (toward a corner and normal to a flat side), the equivalent-cylinder transmission differs from that of ideal hexagonal apertures by at most 1.24 percentage points (Appendix~\ref{sect:appendix_geometry}), so cell orientation has little effect on the modeled transmission profile.

\begin{figure}[htbp]
    \centering
    \includegraphics[width=\textwidth]{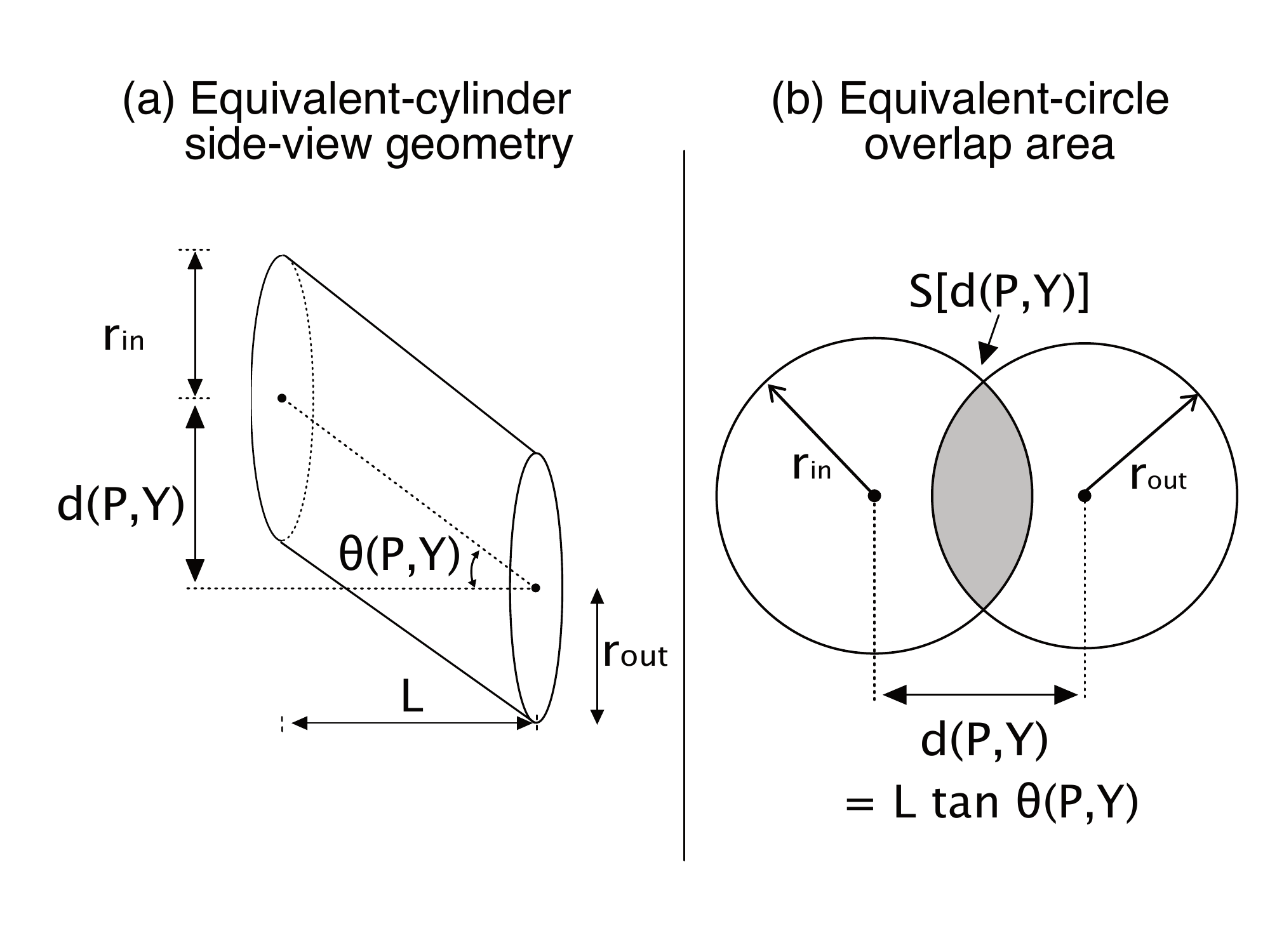}
    \caption{Schematic of the equivalent-cylinder parameters used in the ground calibration fit. (a) Side-view definition of the entrance and exit radii of the equivalent circles, the collimator length $L$, the angular offset $\theta(P,Y)$, and the displacement $d(P,Y)$. (b) Overlap area $S[d(P,Y)]$ between the projected entrance and exit equivalent-circle apertures used to define the transmission.}
    \label{fig:effective_cylinder_model_schematic}
\end{figure}

Figure~\ref{fig:effective_cylinder_model_schematic} shows the side-view geometry that defines $d(P,Y)$ (a) and the overlap area $S[d(P,Y)]$ (b). For a ray incident at an angular offset $\theta$ from the fitted pre-collimator optical axis, the entrance and exit equivalent circles are displaced relative to one another. This angular offset is given by
\begin{equation}
\theta(P, Y) = \frac{\pi}{180 \times 60}\sqrt{(P - P_{\rm c}^{\rm comb})^2 + (Y - Y_{\rm c}^{\rm comb})^2},
\end{equation}
where $P$, $Y$, $P_{\rm c}^{\rm comb}$, and $Y_{\rm c}^{\rm comb}$ are expressed in arcmin, and the prefactor converts the angular distance to radians. The corresponding displacement between the entrance and exit circle centers over the collimator length $L$ is
\begin{equation}
d(P, Y) = L \tan \theta(P, Y).
\label{eq:collimator_shift}
\end{equation}
The overlap area of the two displaced equivalent circles is denoted $S[d(P,Y)]$. We write the fitted pre-collimator transmission as
\begin{equation}
T_{\text{collimator}}(P, Y) = C_{\text{norm}}\, S[d(P, Y)],
\label{eq:collimator_transmission}
\end{equation}
where $C_{\text{norm}}$ (in mm$^{-2}$) is a fitted normalization converting the overlap area into a dimensionless transmission factor relative to the mirror-only scan. Rather than equaling the inverse unit-cell area, $C_{\text{norm}}$ absorbs both the relative source intensity between the two scan days and any transmission loss not captured by the idealized overlap geometry. Equivalently, using the on-axis transmission $T_0 \equiv C_{\text{norm}}S(0)$,
\begin{equation}
T_{\text{collimator}}(P, Y) =
T_0\,\frac{S[d(P, Y)]}{S(0)}.
\label{eq:collimator_transmission_t0}
\end{equation}
For the entrance and exit circular apertures, the overlap area $S(d)$ is given analytically below. To keep the expression compact, let
\begin{equation}
\begin{aligned}
\Delta(d) \equiv {}&
(-d + r_{\text{in}} + r_{\text{out}})(d + r_{\text{in}} - r_{\text{out}})\\
&\times(d - r_{\text{in}} + r_{\text{out}})(d + r_{\text{in}} + r_{\text{out}}).
\end{aligned}
\label{eq:overlap_discriminant}
\end{equation}
The resulting overlap area is
\begin{equation}
S(d) =
\begin{cases}
0 & (d \ge r_{\text{in}} + r_{\text{out}}) \\
\pi \min(r_{\text{in}}^2, r_{\text{out}}^2) & (d \le |r_{\text{in}} - r_{\text{out}}|) \\
\begin{aligned}
&r_{\text{in}}^2 \cos^{-1}\left(\frac{d^2 + r_{\text{in}}^2 - r_{\text{out}}^2}{2 d r_{\text{in}}}\right) \\
&+ r_{\text{out}}^2 \cos^{-1}\left(\frac{d^2 + r_{\text{out}}^2 - r_{\text{in}}^2}{2 d r_{\text{out}}}\right)
- \frac{1}{2}\sqrt{\Delta(d)}
\end{aligned} & (\text{otherwise}).
\end{cases}
\label{eq:overlap_area}
\end{equation}
The overlap area is unchanged when $r_{\text{in}}$ and $r_{\text{out}}$ are exchanged, so these calibration data cannot distinguish their physical entrance/exit assignment.

The fitted effective diameter is defined from the displacement at which the entrance and exit equivalent circles cease to overlap. This limiting displacement, $r_{\text{in}}+r_{\text{out}}$, equals the mean of the two equivalent-circle diameters:
\begin{equation}
D_{\text{eff}} \equiv \frac{2r_{\text{in}} + 2r_{\text{out}}}{2} = r_{\text{in}} + r_{\text{out}}.
\end{equation}
The effective aspect ratio reported below is therefore
\begin{equation}
\frac{L}{D_{\text{eff}}} = \frac{L}{r_{\text{in}} + r_{\text{out}}}.
\label{eq:effective_ar}
\end{equation}
The corresponding effective cutoff angle is $\theta_{\text{eff}}\equiv\arctan(D_{\text{eff}}/L)$. By contrast, setting $d=0$ in Equation~(\ref{eq:overlap_area}) shows that the on-axis transmission is controlled by the smaller equivalent aperture:
\begin{equation}
T_0 = T_{\text{collimator}}(P_{\rm c}^{\rm comb}, Y_{\rm c}^{\rm comb}) = C_{\text{norm}}\,S(0)
= C_{\text{norm}}\, \pi\, \min(r_{\text{in}}, r_{\text{out}})^2.
\label{eq:effective_oar}
\end{equation}

Table~\ref{tab:marshall_fit_stages} summarizes the datasets and free parameters used in the ground calibration analysis.

\begin{table}[htbp]
\centering
\small
\caption{Datasets and free parameters used in the ground calibration analysis of the soft X-ray telescope.}
\label{tab:marshall_fit_stages}
\begin{tabularx}{\linewidth}{@{}l>{\raggedright\arraybackslash}p{0.25\linewidth}>{\raggedright\arraybackslash}X@{}}
\hline
Analysis step & Data used & Free parameters \\ \hline
Mirror response & 10 mirror-only spectra & $I_{0,m}$, $P_{\rm m}^{\rm mir}$, $Y_{\rm m}^{\rm mir}$, $W_m$, $\eta_m$ \\
Pre-collimator response & 25 mirror+pre-collimator spectra & $C_{\text{norm}}$, $r_{\text{in}}$, $r_{\text{out}}$, $P_{\rm c}^{\rm comb}$, $Y_{\rm c}^{\rm comb}$, $P_{\rm m}^{\rm comb}$, $Y_{\rm m}^{\rm comb}$ \\ \hline
\end{tabularx}
\vspace{2pt}
\footnotesize In the mirror+pre-collimator fit, $W_m$ and $\eta_m$ are fixed to the mirror-only best fit, while both optical-axis coordinates are free. The fitted normalization accounts for the relative source intensity between the two scan days.
\end{table}

\subsection{Calibration Results}
\label{sect:marshall_results}
We adopt a Lorentzian profile as the mirror response for the mirror+pre-collimator fit because it reproduces the mirror-only and mirror+pre-collimator calibration data more closely than a Gaussian. Using the 10 mirror-only spectra and the uncertainty treatment in Appendix~\ref{sect:appendix_error_estimation}, the Pseudo-Voigt fit converged to the Lorentzian limit ($\eta_m \simeq 1.0$), with an FWHM of $W_m \simeq 11.3$~arcmin. A pure Lorentzian fit gave the same profile, with $\chi^2_{\mathrm{red}}=0.83$, compared with 2.18 for a pure Gaussian fit. When the mirror+pre-collimator data were fitted using these mirror-response profiles under the same uncertainty treatment and radius constraints, the reduced chi-square was $\chi^2_{\mathrm{red}}=4.23$ with the Lorentzian profile and $28.02$ with the Gaussian profile.

Because the mirror-only scan extended to 4.23~arcmin from the fitted mirror optical axis (within the 5.66~arcmin half-maximum radius), the mirror response at larger off-axis angles is an extrapolation.

In the mirror-only scan, the fitted mirror optical axis is $(P_{\rm m}^{\rm mir},Y_{\rm m}^{\rm mir})\approx(-0.234,+0.014)$~arcmin. Fitting the 25 combined-scan measurements with the mirror-response shape fixed gives the mirror optical axis $(P_{\rm m}^{\rm comb},Y_{\rm m}^{\rm comb})=(-0.42\pm0.10,+0.74\pm0.10)$~arcmin and the pre-collimator optical axis $(P_{\rm c}^{\rm comb},Y_{\rm c}^{\rm comb})=(-0.48\pm0.09,-0.52\pm0.09)$~arcmin. We estimated the quoted $1\sigma$ uncertainties as the standard deviations from a conditional parametric bootstrap at the measured scan positions, combining Poisson counting errors with an empirical 1.375\% fractional floor derived from mirror-only residuals (Appendix~\ref{sect:appendix_error_estimation}). Table~\ref{tab:marshall_results} lists these fitted coordinates along with the transmission parameters.

\begin{figure}[htbp]
    \centering
    \includegraphics[width=0.98\textwidth]{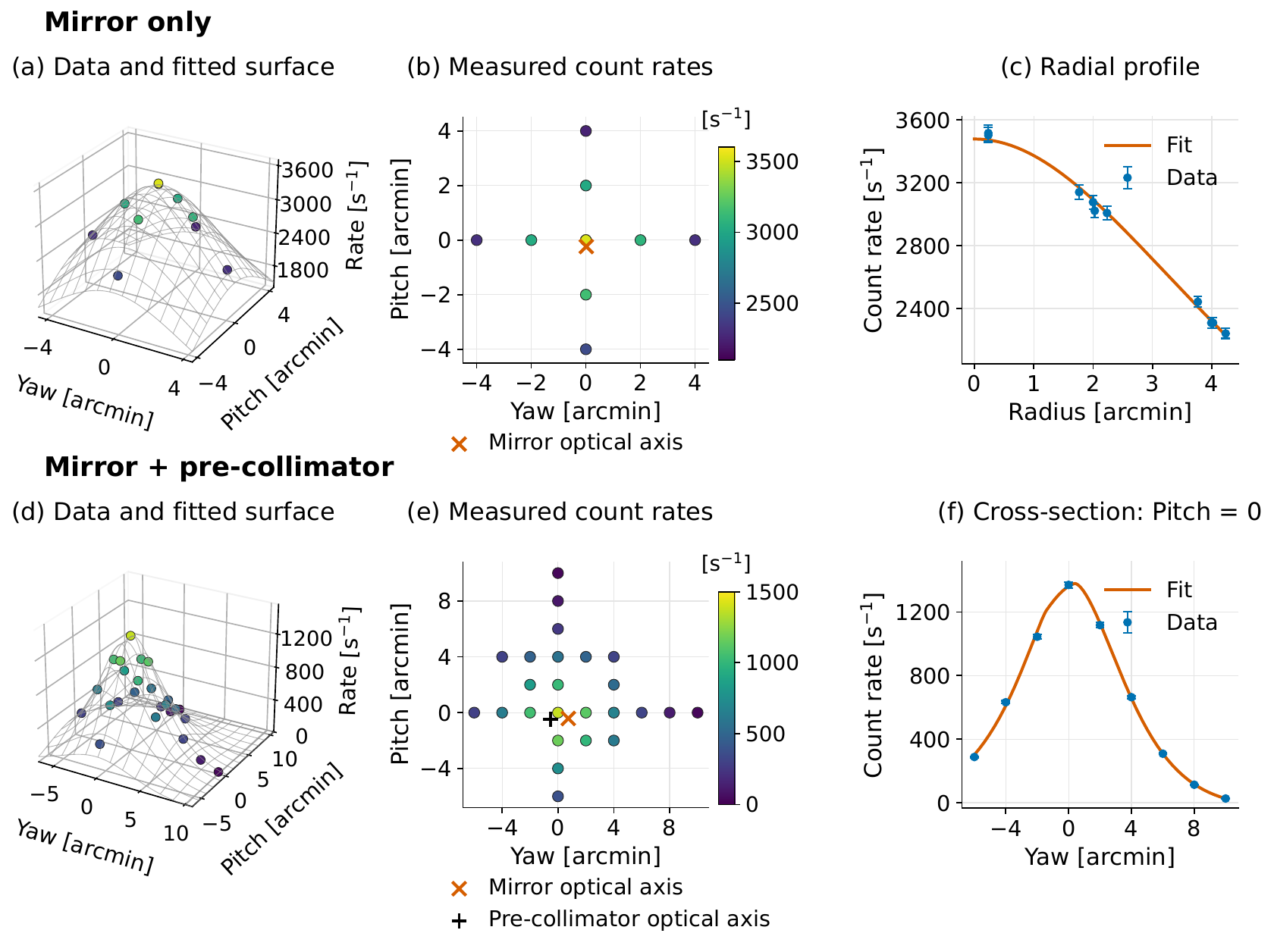}
    \caption{Ground-calibration count rates and fitted responses. Top: mirror-only scan; bottom: mirror+pre-collimator scan. (a, d) Measured rates and fitted model surfaces (wireframes). (b, e) Measured rates at the scan positions, with a separate color scale for each row. Orange crosses mark the mirror optical axis in each scan; the black plus marks the pre-collimator optical axis in the mirror+pre-collimator scan. (c) Radial profile about the mirror-only optical axis. (f) Mirror+pre-collimator cross section at $P=0$. Error bars in (c, f) show the counting and empirical systematic errors used in the fits.}
    \label{fig:intensity_distributions}
\end{figure}

Figure~\ref{fig:intensity_distributions} shows the measured count-rate distributions and fitted 2D responses for the mirror-only (a, b) and mirror+pre-collimator (d, e) scans. The radial profile of the mirror-only scan (c) and the $P=0$ cross section of the mirror+pre-collimator scan (f) illustrate the agreement between the measurements and the corresponding model curves.

The combined-scan fit gives equivalent radii of 306.4 and 362.3~\textmu m, yielding an effective aspect ratio $L/D_{\text{eff}}=282.64\pm2.06$, an on-axis transmission $T_0=(40.05\pm0.75)\%$, and an effective cutoff angle $\theta_{\text{eff}}=12.16\pm0.09$~arcmin. This solution was recovered from multiple initial parameter sets under the symmetric radius bounds (Appendix~\ref{sect:appendix_error_estimation}).

\begin{figure}[htbp]
    \centering
    \includegraphics[width=0.92\textwidth]{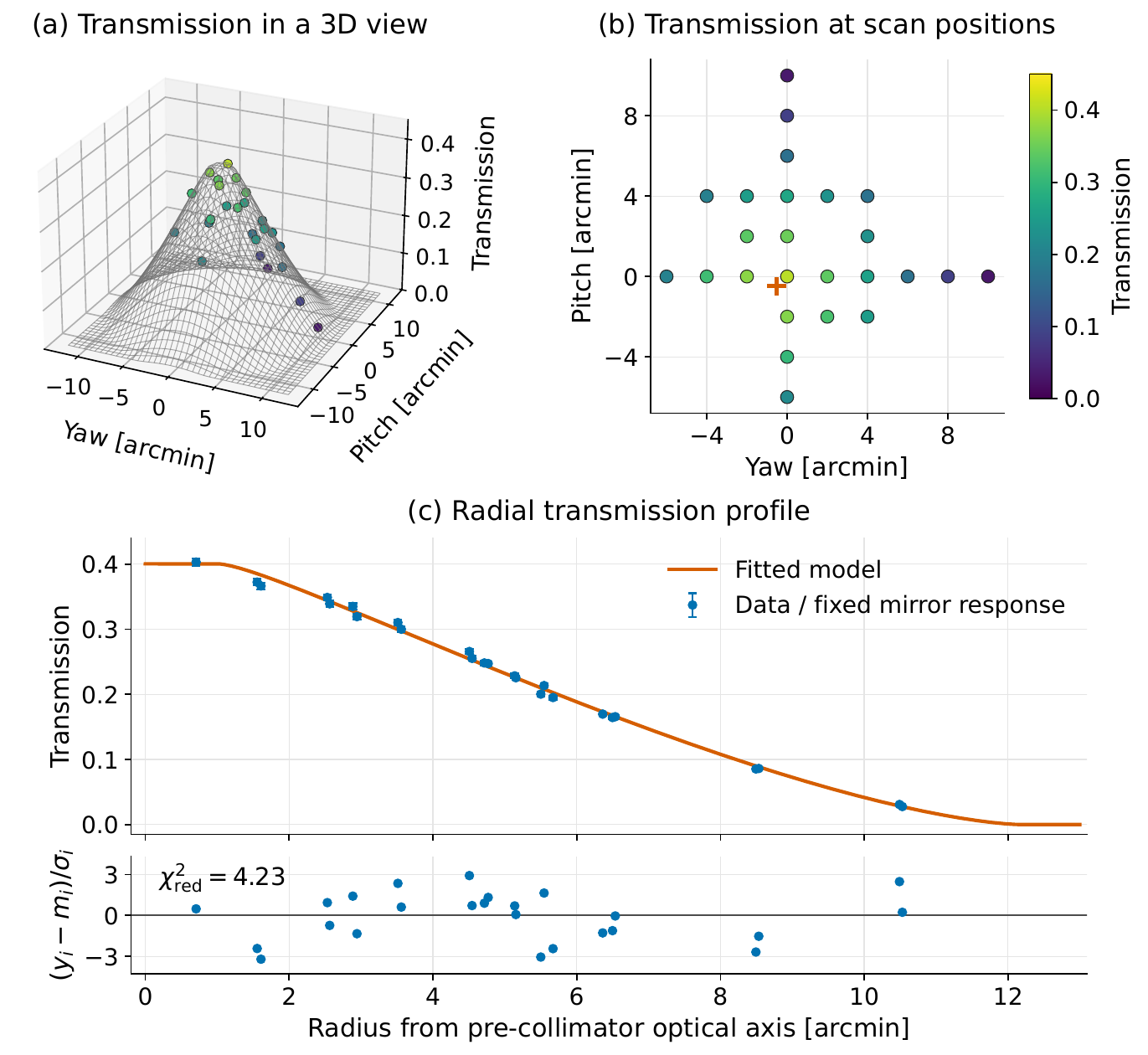}
    \caption{Ground-calibration transmission and residuals. Top: (a) fitted transmission surface and measurements in a 3D view; (b) transmission at the 25 scan positions, with the orange plus marking the fitted pre-collimator optical axis. Bottom: (c) radial transmission profile with standardized residuals $(y_i-m_i)/\sigma_i$ (where $\sigma_i \equiv \sigma_{\mathrm{tot},i}$ in Appendix~\ref{sect:appendix_error_estimation}) below. For display, measured count rates and their fit errors are divided by the fixed mirror response at each scan position. Error bars include counting and empirical systematic errors used in the fit, with no mirror-parameter uncertainty added. The residuals are identical to those in count-rate space.}
    \label{fig:alignment_result}
\end{figure}

Figure~\ref{fig:alignment_result} shows that the equivalent-cylinder model captures the overall 2D angular dependence of the measured mirror+\allowbreak{}pre-collimator transmission (a, b), with residual differences at individual scan positions in the radial profile and standardized residuals (c). The fit gives $\chi^2=76.14$ and $\chi^2_{\mathrm{red}}=4.23$ for 25 measurements and seven free parameters. Variations in channel shape and differences among cells, which are not represented by the model, may contribute to this mismatch.

\begin{table}[htbp]
\centering
\small
\caption{Ground-calibration fit results with independent radii bounded above by 0.365~mm (Section~\ref{sect:analysis_model}). The quoted $1\sigma$ uncertainties are the standard deviations of 1000 parametric bootstrap realizations with the mirror-only reference fit held fixed.}
\label{tab:marshall_results}
\renewcommand{\arraystretch}{1.15}
\begin{tabularx}{\linewidth}{@{}ll>{\raggedright\arraybackslash}X@{}}
\hline
Item & Estimated value & $1\sigma$ uncertainty \\ \hline
Cutoff angle $\theta_{\text{eff}}$ & 12.16~arcmin & 0.09~arcmin \\
On-axis transmission $T_0$ & $40.05\%$ & 0.75 percentage points \\
Effective aspect ratio $L/D_{\text{eff}}$ & $282.64$ & $2.06$ \\
\hline
Mirror optical axis $P_{\rm m}^{\rm comb}$ & $-0.42$~arcmin & $0.10$~arcmin \\
Mirror optical axis $Y_{\rm m}^{\rm comb}$ & $+0.74$~arcmin & $0.10$~arcmin \\
Pre-collimator optical axis $P_{\rm c}^{\rm comb}$ & $-0.48$~arcmin & $0.09$~arcmin \\
Pre-collimator optical axis $Y_{\rm c}^{\rm comb}$ & $-0.52$~arcmin & $0.09$~arcmin \\
Effective radius $r_{\text{in}}$ & $306.4$~\textmu m & $5.2$~\textmu m \\
Effective radius $r_{\text{out}}$ & $362.3$~\textmu m & $2.7$~\textmu m \\
Normalization $C_{\text{norm}}$ & $1.358$~mm$^{-2}$ & $0.027$~mm$^{-2}$ \\
Mirror+pre-collimator fit $\chi^2_{\mathrm{red}}$ & 4.23 & --- \\ \hline
\end{tabularx}
\end{table}

The fitted cutoff angle is below the 13~arcmin design reference and close to the nominal hexagonal value of 12.7~arcmin. The effective on-axis transmission is consistent with the 40\% criterion, but falls below the 60\% nominal geometric OAR. Thermal distortion during fabrication may contribute to this shortfall by reducing the clear aperture along the channels. The titanium alloy's low thermal conductivity can promote heat accumulation during fabrication and distortion during subsequent cooling. Materials with higher thermal conductivity and lower thermal expansion could be considered to reduce distortion. Their suitability would also depend on X-ray attenuation, mass, mechanical strength, and the feasibility of printing the thin-walled honeycomb.

\section{Flight Evaluation of Stray Light Suppression by the Pre-collimator}
\label{sect:flight_performance}

FOXSI-4 was launched on April 17, 2024, from the Poker Flat Research Range, Alaska. During the solar observing phase, the soft X-ray telescope analyzed here used a CMOS detector with the high-resolution MSFC optic and observed the decay phase of a GOES M1.6 flare that peaked at 22:08~UTC. We use these flight data to test whether the pre-collimator geometry calibrated on the ground explains the observed single-bounce ghost-ray morphology and count-rate ratios under actual solar observing conditions.

\subsection{Flight Data and Analysis Method}
\label{sect:flight_data_method}

The flight comparison uses two FOXSI-4 observing intervals, hereafter denoted P0 and P1. Pointing positions are given as angular offsets (Solar X, Solar Y) from the solar disk center. Solar X increases toward solar west, and Solar Y toward solar north. P0 observed the flare vicinity from 22:17:20 to 22:18:19~UTC, with the nominal pointing axis near Solar X $= -392$~arcsec and Solar Y $= -48$~arcsec. P1 observed the northern active region from 22:18:24 to 22:19:15~UTC, with the nominal pointing axis near Solar X $= -392$~arcsec and Solar Y $= +473$~arcsec. These pointings place the flare and active region emission at different off-axis angles relative to the mirror optical axis, producing distinct single-bounce ghost-ray morphologies in the detector images. Appendix~\ref{sect:appendix_alignment} summarizes the jitter correction based on CMOS and Solar Aspect and Alignment System (SAAS) data, event extraction, and detector-to-solar registration used to define the common solar coordinate frame.

We use wide-field Hinode X-Ray Telescope (XRT) images (\texttt{Al\_poly/Open} filter) as inputs to the ray-tracing simulations \cite{golub_x-ray_2007}. The single-filter XRT images provide broadband intensity distributions, which we use as relative spatial source distributions without conversion to brightness in the FOXSI energy band. The images cover approximately 35~arcmin at 8.23~arcsec per pixel, which resolves the 2.6--5.8~arcmin flare and active-region sources for the large-scale ghost-ray comparison.

The flight analysis proceeds in three steps. First, because the mirror axis is offset from the nominal rocket pointing and CMOS center, we infer its solar coordinates from the P0 and P1 single-bounce morphology (Section~\ref{sect:mirror_axis_inference}). Second, holding the ground-calibrated, shim-corrected offset magnitude fixed, we select a representative pre-collimator offset direction from the P1 upper/lower lobe ratio (Section~\ref{sect:collimator_axis_inference}). Third, with both axes fixed, we compare the P1 morphology and regional P1/P0 count-rate ratios against ray traces with and without the pre-collimator (Section~\ref{sect:flight_performance_evaluation}).

\begin{figure}[htbp]
    \centering
    \includegraphics[width=0.98\textwidth]{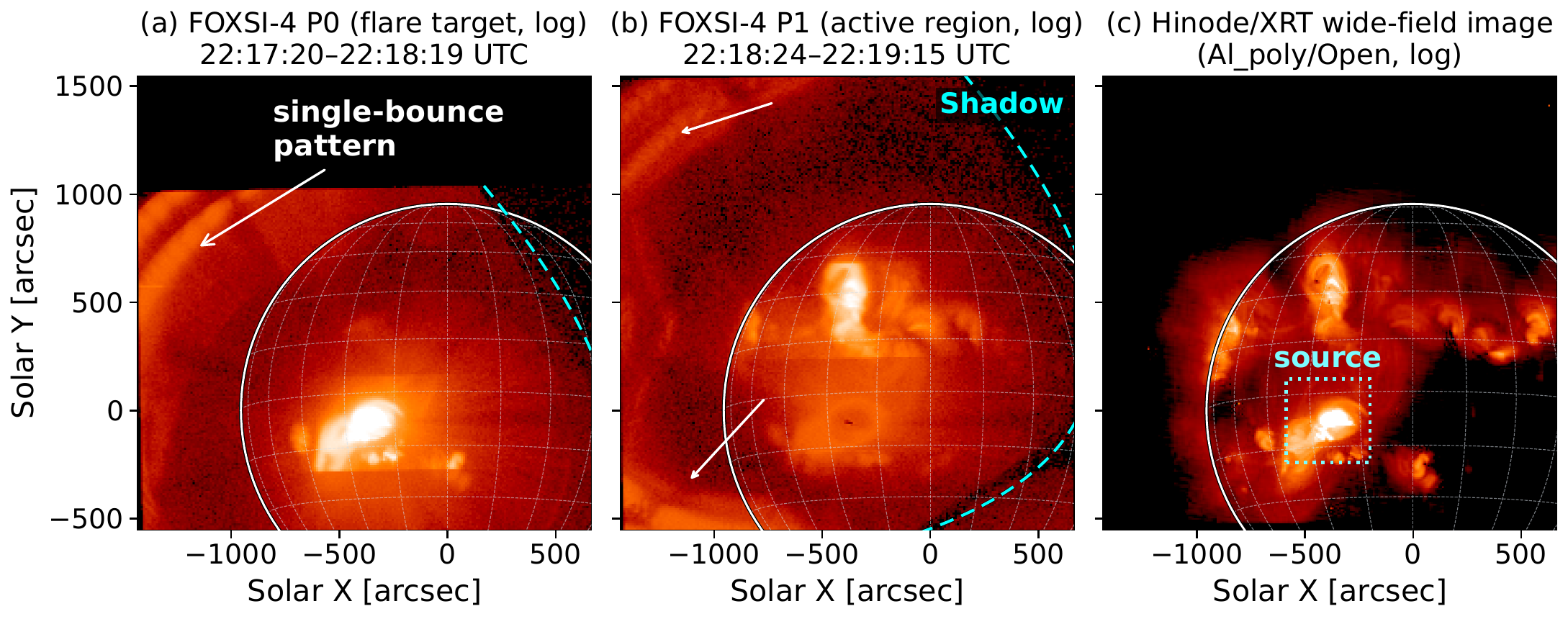}
    \caption{FOXSI-4 X-ray images during the P0 and P1 rocket pointings. The observed maps use 10~arcsec display bins on a common logarithmic count-rate surface-density scale. (a), (b) P0 and P1 X-ray images in solar coordinates; P0 is centered on the flare and P1 on the northern active region. White arrows mark the single-bounce patterns; cyan dashed lines indicate the boundary used to exclude the attenuation-filter mechanism shadow in both panels. (c) Wide-field Hinode/XRT image, with the solar limb (white), the Stonyhurst heliographic grid every 15$^\circ$ (dashed), and the dotted box marking the flare-centered source crop used for the mirror-axis inference (Section~\ref{sect:mirror_axis_inference}).}
    \label{fig:flight_overview_p00_p01_pointing}
\end{figure}

Figure~\ref{fig:flight_overview_p00_p01_pointing} shows the FOXSI-4 X-ray images during the P0 and P1 rocket pointings (a, b), together with the wide-field Hinode/XRT image used to define the ray-tracing input (c). All panels are displayed in the same solar coordinate frame, and the dotted box in panel (c) marks the flare-centered source crop for the mirror-axis inference described in Section~\ref{sect:mirror_axis_inference}. The attenuation-filter mechanism shadow, indicated by cyan dashed lines in panels (a) and (b), is excluded from the regional comparison in Section~\ref{sect:flight_performance_evaluation}.

\subsection{Mirror Axis Inference from the Single-Bounce Ghost Ray Morphology}
\label{sect:mirror_axis_inference}

In the first step of the flight analysis, we inferred the mirror axis from the morphology of the single-bounce ghost-ray pattern. Because the position and shape of these single-bounce arcs depend sensitively on the off-axis angle from the mirror axis, they constrain the mirror axis directly. For the mirror-axis inference, we used the flare-centered XRT crop shown in Figure~\ref{fig:flight_overview_p00_p01_pointing}(c) as the ray-tracing source distribution. Restricting the input to this crop concentrated the sampled photons on the flare emission that dominates the single-bounce morphology and reduced the computational cost of the grid search.

We subtracted the background from the XRT flare crop, normalized it as a relative spatial source distribution, and sampled it with the FOXSI ray-tracing tool \cite{christe_foxsi-optics-sim_2019}. We ran these simulations in a mirror-only configuration because the single-bounce arc locations are set by the mirror axis independently of the pre-collimator orientation. Each candidate was specified by its P0 mirror-axis position $(m_{x0},m_{y0})$ in solar coordinates (Solar X, Solar Y), and the corresponding P1 mirror-axis position was obtained by adding the P0-to-P1 pointing offset reconstructed from the CMOS--SAAS pointing history (Appendix~\ref{sect:appendix_registration}). Each simulated pattern was transformed to the same solar coordinate frame as the integrated P0 and P1 detector images for morphology comparison, with $(m_{x0},m_{y0})$ as the only fitted quantity in this step.

To evaluate candidate mirror-axis positions, we compared the observed and simulated single-bounce morphologies in regions dominated by the single-bounce signal. The flare core was excluded so that the fit was driven by the off-axis ghost-ray pattern rather than by direct flare emission. For each candidate, the observed and simulated images were normalized within the adopted comparison mask, and the morphology score combined spatial overlap with normalized correlation. The P0 comparison used two bands following the arcs from the two mirror shells, while P1 used the outer single-bounce lobe along the left edge. Appendix~\ref{sect:appendix_mirror_axis_score} provides the comparison region definitions, score formula, and sensitivity check for the scoring weights.

We searched over P0 mirror-axis positions $(m_{x0},m_{y0})$ in solar coordinates using a 1.25~arcsec coarse grid followed by a 0.625~arcsec refinement grid and obtained a best-fit solution of $(m_{x0},m_{y0}) = (-242.0,-203.3)$~arcsec. Relative to this inferred mirror axis, the flare reference position at $(-391.5,-47.7)$~arcsec (the center of the XRT flare crop) moves from an off-axis angle of 3.60~arcmin in P0 to 7.14~arcmin in P1, which drives the pronounced change in single-bounce ghost-ray morphology between the two pointings.

\begin{figure}[htbp]
    \centering
    \includegraphics[width=0.95\textwidth]{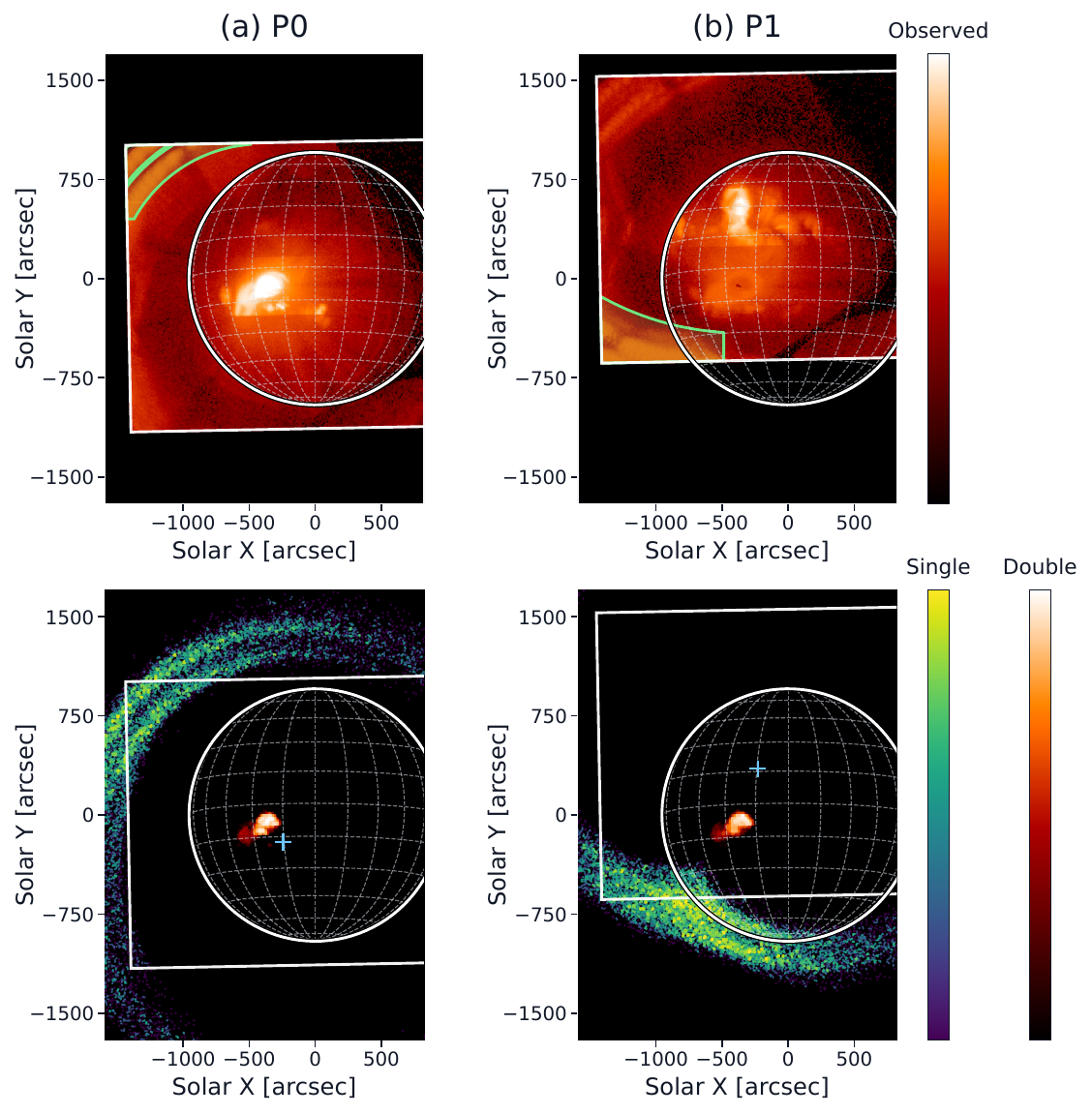}
    \caption{Joint mirror-axis fit using the P0 (a) and P1 (b) event maps. Upper panels show the observations in solar coordinates, using 10~arcsec bins and the same logarithmic count-rate surface-density scale as Figure~\ref{fig:flight_overview_p00_p01_pointing}; green outlines mark the fitting regions. Lower panels show the mirror-only ray traces, with a subset of simulated rays colored by local point density on separate single- and double-reflection scales shared between P0 and P1. White outlines mark the CMOS field and solar limb, the heliographic grid has $15^{\circ}$ spacing, and blue plus signs mark the inferred mirror axis.}
    \label{fig:flight_mirror_axis_fit_p00_p01}
\end{figure}

Figure~\ref{fig:flight_mirror_axis_fit_p00_p01}(a) and (b) show the corresponding comparison at the best-fit solution. The mirror-only simulation reproduces the principal single-bounce morphology in both periods, including the arcs from the two mirror shells used in the morphology score. The radial dark portions in the observed arcs are shadows cast by the spokes supporting the mirror shells (Figure~\ref{fig:mirror_module_blockers}, right), which are not included in the ray trace. The shadow edges are too diffuse to constrain the mirror axis further, so we use the large-scale single-bounce morphology for the axis inference.

\subsection{Pre-collimator Axis Inference}
\label{sect:collimator_axis_inference}

In the second step of the flight analysis, we determined a representative direction for the pre-collimator axis relative to the inferred mirror axis from the P1 single-bounce ghost-ray lobes. To reduce the number of free parameters, we fixed the magnitude of the offset between the mirror and pre-collimator axes at its preflight model value of 0.072~arcmin (derived below) and varied only its position angle $\phi_{\mathrm{c}}$. Here $\phi_{\mathrm{c}}$ is measured counterclockwise from solar $+X$ to the vector from the mirror axis to the pre-collimator axis. No direct measurement after shim installation or launch is available, so we assume that this preflight alignment was retained through launch.

To derive this 0.072~arcmin value, we combined the axis offset from the ground calibration with the correction for shims installed before launch. Based on a rough preflight alignment estimate, 40, 30, and 0~\textmu m shims were placed at three mounting points spaced $120^{\circ}$ apart on a 63.5~mm radius interface. Modeled as a rigid plane, these shims give an angular correction of $(+0.002, -1.301)$~arcmin in (Pitch, Yaw). Adding this correction to the ground offset $(P_{\rm m}^{\rm comb}-P_{\rm c}^{\rm comb}, Y_{\rm m}^{\rm comb}-Y_{\rm c}^{\rm comb}) = (+0.056, +1.260)$~arcmin (Section~\ref{sect:marshall_results}, Table~\ref{tab:marshall_results}) yields a nominal residual of $(+0.058, -0.042)$~arcmin (all values computed before rounding), whose magnitude is 0.072~arcmin.

For the $\phi_{\mathrm{c}}$ inference, only P1 shows both the upper and lower single-bounce lobes along the left edge clearly enough for a directional comparison. We therefore selected the $\phi_{\mathrm{c}}$ that minimizes the mismatch in the upper/lower ratio of event counts measured in two polygonal regions placed on those lobes near the upper-left and lower-left corners of the P1 common CMOS field of view. We first scanned a full $360^{\circ}$ rotation and then locally refined the range with the smallest mismatch. The corresponding P1 single-bounce ray trace used the full wide-field XRT frame acquired during P1 so that off-axis emission from active-region structures outside the flare crop was also included. The resulting scan is shown in Appendix~\ref{sect:appendix_mirror_axis_score}.

\begin{figure}[htbp]
    \centering
    \includegraphics[width=0.54\textwidth]{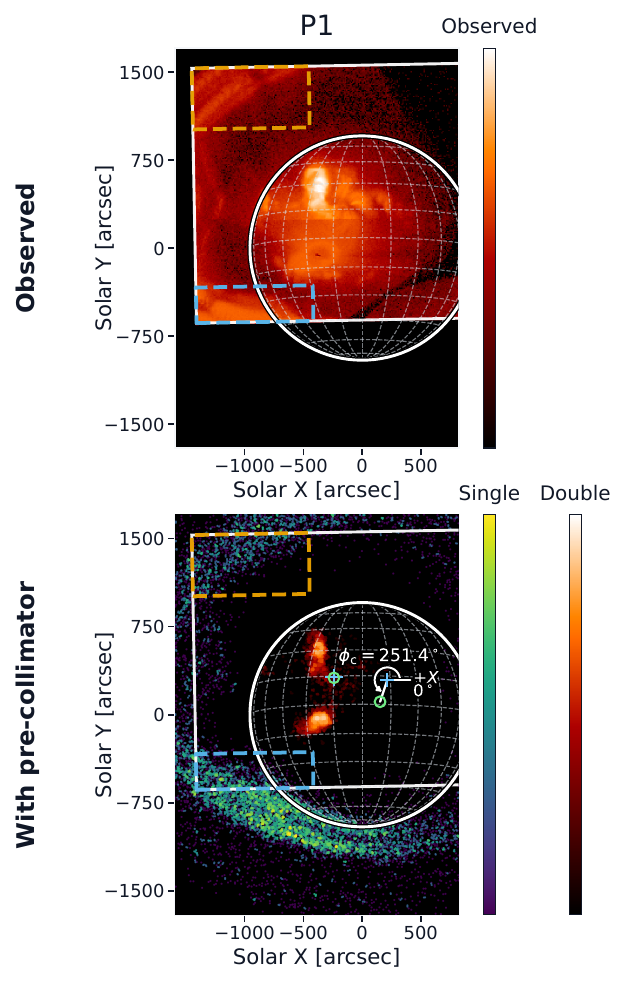}
    \caption{P1 comparison at the representative direction $\phi_{\mathrm{c}}=251.4^{\circ}$. Top: observed detector event map in solar coordinates. Bottom: pre-collimator ray trace at the same direction. Image rendering and coordinate guides follow Figure~\ref{fig:flight_mirror_axis_fit_p00_p01}. The orange and cyan polygons mark the upper and lower single-bounce lobe regions used in the directional inference. In the lower panel, a blue plus marks the fitted mirror axis and a green circle marks the pre-collimator axis, separated by 0.072~arcmin. The enlarged sketch to the right of the axes shows the direction from the mirror axis to the pre-collimator axis: $\phi_{\mathrm{c}}$ is measured counterclockwise from solar $+X$ ($0^{\circ}$).}
    \label{fig:flight_p1_upper_lower_lobe_comparison}
\end{figure}

The observed upper/lower ratio in the P1 polygons is $R_{\mathrm{obs}}=0.3967$ (68\% exact conditional interval of 0.3950--0.3984). Across the scan, all simulated ratios lie above this interval, with the smallest mismatch at $\phi_{\mathrm{c}}=251.4^{\circ}$ (simulated ratio 1.2591; possible causes of this contrast discrepancy are discussed in Section~\ref{sect:flight_performance_evaluation}). We therefore treat $\phi_{\mathrm{c}}=251.4^{\circ}$ as a representative direction for the comparisons below rather than as a precisely measured angle. At this direction, the simulation reproduces the broad morphology of both lobes along the left edge (Figure~\ref{fig:flight_p1_upper_lower_lobe_comparison}).

\subsection{Flight Performance Evaluation of the Pre-collimator}
\label{sect:flight_performance_evaluation}

We compared ray traces incorporating the ground-calibrated pre-collimator (the pre-collimator model) against otherwise identical traces without it (the no-collimator model) to test which reproduces the spatial variation in the observed P1/P0 count-rate ratios of detected X-ray photons more closely. The mirror axis and pre-collimator offset direction were fixed at the values adopted in Sections~\ref{sect:mirror_axis_inference} and~\ref{sect:collimator_axis_inference}.

\begin{figure}[htbp]
    \centering
    \includegraphics[width=\textwidth]{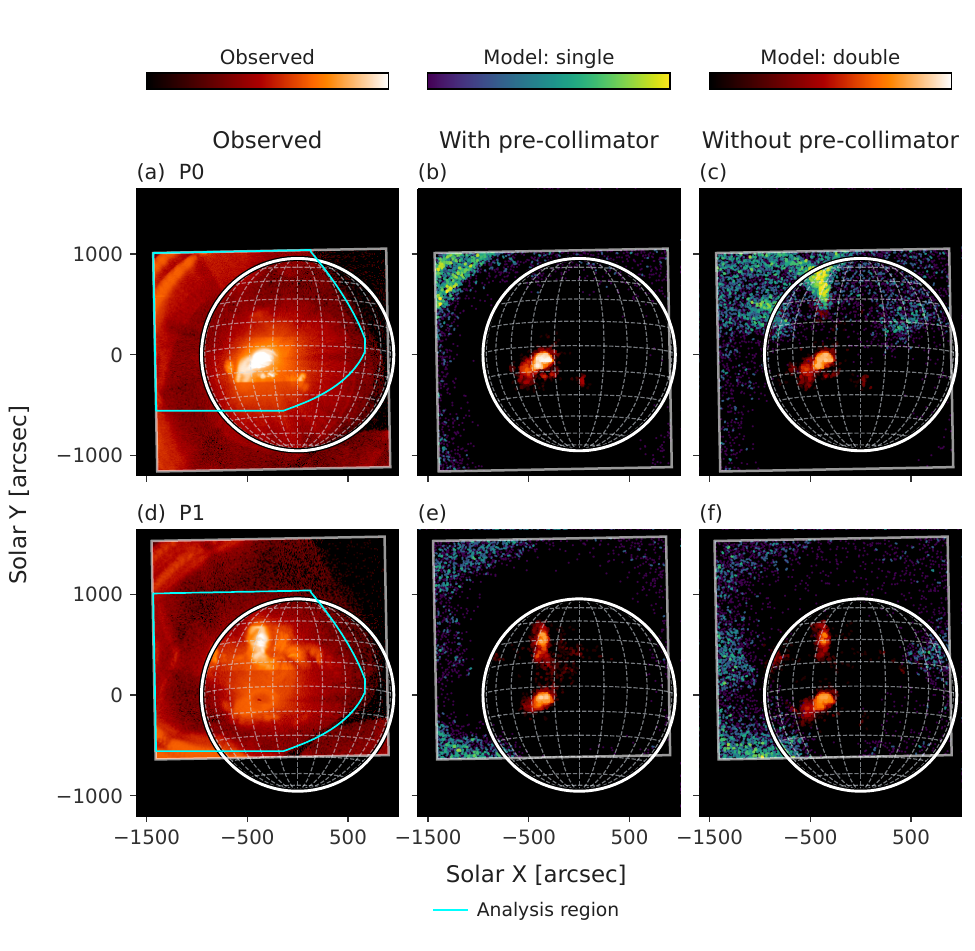}
    \caption{Observed X-ray images (a, d) and ray traces with (b, e) and without (c, f) the pre-collimator for P0 (top row) and P1 (bottom row). Image rendering and coordinate guides follow Figure~\ref{fig:flight_mirror_axis_fit_p00_p01}, and component color scales are shared across models and pointings. Cyan outlines in (a) and (d) mark the common analysis region within both XRT input fields after shadow exclusion.}
    \label{fig:flight_comparison_domain}
\end{figure}

Figure~\ref{fig:flight_comparison_domain} shows the observed images (a, d), the simulated images with (b, e) and without (c, f) the pre-collimator, and the common P0/P1 analysis region within both XRT input fields. We excluded the shadow cast by the attenuation-filter mechanism because it is not included in the ray trace. This shadow is fixed relative to the detector, so the same exclusion mask was applied in detector-relative coordinates to both pointings. We divided the remaining common solar coordinate area into 28 nonempty cells using a regular 400~arcsec grid. Unlike the mirror-axis fit, this comparison does not exclude the flare core, so it includes the focused emission as well as the ghost rays.

\begin{figure}[htbp]
    \centering
    \includegraphics[width=\textwidth]{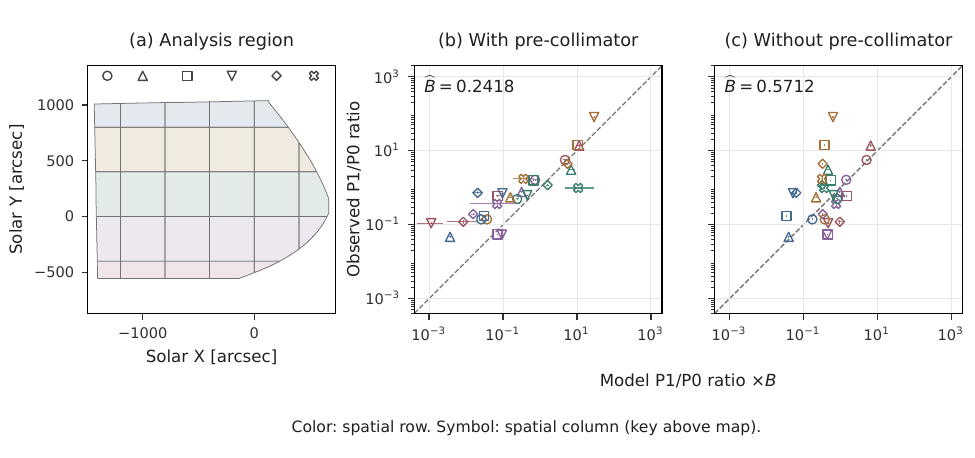}
    \caption{Regional P1/P0 count-rate comparison. (a) Common analysis region divided into 28 cells. (b, c) Observed versus model P1/P0 count-rate ratios with and without the pre-collimator, respectively. Colors and symbols identify rows and columns in (a). Model ratios are scaled by one common factor $B$ per model, with the fitted value $\widehat{B}$ shown in each panel, and dashed lines indicate equality. Error bars show central 95\% credible intervals from counting and Monte Carlo uncertainties, with $B$ held fixed.}
    \label{fig:flight_regional_response}
\end{figure}

The source intensity in the FOXSI band may change between P0 and P1 by an unknown factor. The XRT source maps are normalized independently and sampled with the same incident-ray count, so the simulations do not predict the FOXSI-band source-intensity ratio between the two periods. We therefore fitted one count-rate multiplier $B$ per model across all 28 cells shown in Figure~\ref{fig:flight_regional_response}(a), giving both models the same single normalization freedom. We evaluated both models with the same joint count likelihood, accounting for observed counting statistics and finite Monte Carlo sampling, and assessed agreement using the deviance, with smaller values indicating closer agreement (Appendix~\ref{sect:appendix_regional_comparison}).

In Figure~\ref{fig:flight_comparison_domain}, the no-collimator model (c, f) predicts widespread single-bounce ghost rays across the field, whereas the pre-collimator model (b, e) suppresses most of this emission and reproduces the observed ghost-ray arcs and their change between pointings (a, d) much more closely. Similarly, Figure~\ref{fig:flight_regional_response}(b) and (c) show that the pre-collimator model tracks the observed spatial variation in P1/P0 count-rate ratios over roughly four orders of magnitude along the equality line, whereas the no-collimator model compresses the predicted ratios into a much narrower range. Under the same treatment of normalization and sampling uncertainty, the pre-collimator model yields a deviance of 47,294, compared with 2,250,768 for the no-collimator model.

Residual discrepancies remain larger than the counting and Monte Carlo uncertainties. The upper/lower lobe contrast is not fully reproduced, and the observed X-ray emission around the flare is broader than in the simulation. These discrepancies may partly result from using broadband XRT images to approximate the FOXSI-4 source distribution, omitting mirror microroughness scattering, and omitting attenuation due to reflectivity that varies with photon energy and incidence angle.

Three limitations remain in this flight test: the unknown P1/P0 source-intensity ratio precludes an independent measurement of absolute suppression efficiency, the single-filter XRT inputs do not support energy-resolved comparisons, and the data do not separately identify transmission through or reflection at the pre-collimator walls. Together with the ground-calibrated angular transmission, however, the spatial comparison across the 28 regions provides experimental evidence for angle-dependent ghost-ray suppression under solar observing conditions.

\section{Summary and Conclusion}
\label{sect:summary}

We developed a metal 3D-printed honeycomb pre-collimator for the Marshall soft X-ray telescope on FOXSI-4. The design requirements were to suppress ghost rays from sources beyond 13~arcmin off axis while maintaining at least 40\% on-axis transmission.

The nominal design specified a cutoff angle of $\theta_{\text{hex}}=12.7$~arcmin and a geometric OAR of 60\%. The ground calibration yielded an effective aspect ratio of $282.64\pm2.06$, an effective cutoff angle of $12.16\pm0.09$~arcmin, and an effective on-axis transmission of $(40.05\pm0.75)\%$. The cutoff is below the 13~arcmin reference, and the on-axis transmission is consistent with the 40\% criterion.

The flight analysis used the single-bounce morphology to constrain the mirror axis and the P1 upper/lower lobe ratio to select a representative pre-collimator offset direction of $\phi_{\mathrm{c}}=251.4^{\circ}$. With that geometry fixed, we compared the P1/P0 count-rate ratios of detected X-ray photons across 28 common regions. Using one common normalization per model, the count-likelihood deviance was 47,294 for the pre-collimator model and 2,250,768 for the no-collimator model. The substantially lower deviance shows that the pre-collimator model reproduces the observed spatial variation more closely than the no-collimator model.

The ground-calibrated angular transmission and the flight comparison provide experimental evidence for angle-dependent ghost-ray suppression under solar observing conditions. These results demonstrate that metal 3D printing can produce high-aspect-ratio honeycomb collimators for Wolter-I X-ray telescopes.

\appendix
\renewcommand{\theHsection}{appendix.\Alph{section}}
\renewcommand{\theHsubsection}{appendix.\Alph{section}.\arabic{subsection}}

\section{Spectral Verification of the Ground Calibration Data}
\label{sect:appendix_spectra}
\begin{figure}[htbp]
    \centering
    \includegraphics[width=0.98\textwidth]{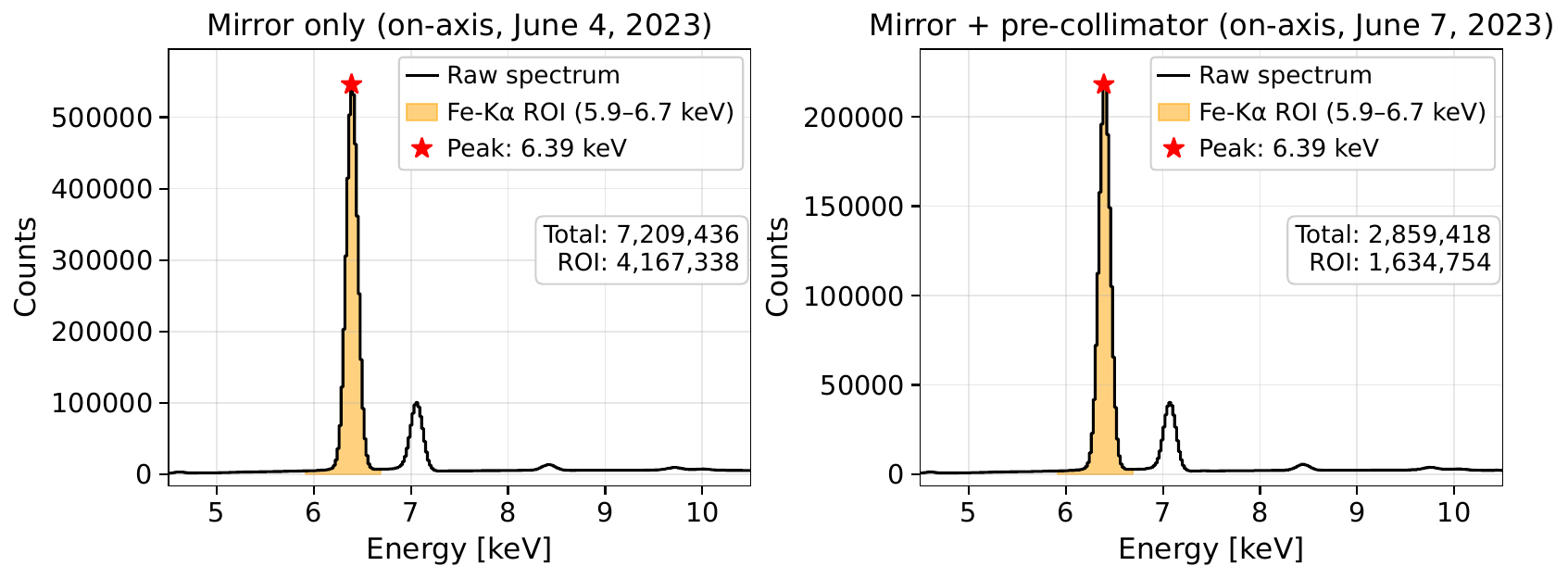}
    \caption{Representative on-axis spectra used to define the Fe-K$\alpha$ signal band. Left: mirror only, acquired on June 4, 2023. Right: mirror+pre-collimator, acquired on June 7, 2023. Both measurements used the same tube setting (25.05~kV, 0.30~mA). Black curves show the raw spectra, orange shading marks the 5.9--6.7~keV integration band (labeled ``ROI,'' region of interest, in the figure), and red stars mark the peak channel (6.39~keV).}
    \label{fig:spectra_verification}
\end{figure}

Figure~\ref{fig:spectra_verification} shows representative spectra from the ground calibration. Both on-axis datasets exhibit a clear Fe-K$\alpha$ peak with low background, supporting the 5.9--6.7~keV signal band used in the ground calibration analysis.

\section{Ground Calibration Uncertainty Treatment}
\label{sect:appendix_error_estimation}
Potential error sources in the ground calibration fit include counting statistics, background subtraction, spatial nonuniformity of the beam, source intensity variations during and between scans, repeatability of the stage positions, and residual mismatch between the analytic model and the measured profiles. Spatial nonuniformity can affect the angular response as the entrance samples different parts of the beam during rotation. We propagated signal and background counting uncertainties and used an empirical fractional floor for additional pointwise scatter.

For each spectrum, the statistical variance combines the Poisson contributions from the signal and both background sidebands: $\sigma_{\mathrm{stat},i}^2=(S_i+\alpha_i^2 L_i+\beta_i^2 U_i)/t_i^2$. Here $S_i$, $L_i$, and $U_i$ are the raw counts in the signal, lower-sideband, and upper-sideband intervals, $t_i$ is the live time, and $\alpha_i$ and $\beta_i$ are the linear-interpolation weights for the background estimate $\alpha_i L_i+\beta_i U_i$. The mirror-only reference scan was first fitted with these statistical errors only. We then determined a single fractional systematic floor $f_{\mathrm{sys}}$ by refitting all five mirror parameters at each trial floor until the ordinary $\chi^2/(10-5)$ reached unity. The resulting value was $f_{\mathrm{sys}} = 0.01375$, and the uncertainty assigned to each scan point in both datasets was
\begin{equation}
\sigma_{\mathrm{tot},i}^2 = \sigma_{\mathrm{stat},i}^2 + (f_{\mathrm{sys}} \, y_i)^2,
\end{equation}
where $y_i$ is the measured count rate at that point. The intensity normalization is fitted explicitly, allowing an overall scale difference between scan days, and the empirical floor represents the pointwise scatter remaining after this adjustment. We treat this scatter as uncorrelated between scan points and with counting noise, adding their variances in quadrature. This empirical floor captures residual pointwise scatter rather than separating individual spatial or temporal beam biases.

We assume a common fractional floor $f_{\mathrm{sys}}$ for the two scans, which used the same mirror, measurement setup, and X-ray tube settings. In our model, the pre-collimator transmission multiplies the mirror response, so a fractional error in the mirror response produces the same fractional error in the predicted combined count rate, motivating a shared $f_{\mathrm{sys}}$. With the mirror-response shape fixed, varying $f_{\mathrm{sys}}$ from 0.5 to 2 times the adopted value (0.687--2.749\%) and refitting the combined scan changed $T_0$ by at most 0.089 percentage points and $\theta_{\text{eff}}$ by at most 0.065~arcmin relative to the adopted fit. Both changes are smaller than the quoted $1\sigma$ uncertainties, although their conditional bootstrap uncertainties increase with $f_{\mathrm{sys}}$.

For a model prediction $m_i$ evaluated at the same scan coordinate as measured count rate $y_i$, the reported goodness-of-fit statistic is
\begin{equation}
\chi^2 = \sum_i \left(\frac{y_i-m_i}{\sigma_{\mathrm{tot},i}}\right)^2,
\qquad
\chi^2_{\mathrm{red}} = \frac{\chi^2}{\nu},
\label{eq:chi2_statistic}
\end{equation}
where $\nu$ is the number of data points minus the number of fitted parameters.
In the nonlinear optimization, we used the standardized residuals $(y_i-m_i)/\sigma_{\mathrm{tot},i}$ with a soft-L1 loss function that reduces the influence of large residuals, whereas the reported $\chi^2$ values use the ordinary quadratic statistic above. Under the adopted symmetric radius bounds ($0.001 \le r_{\text{in}}, r_{\text{out}} \le 0.365$~mm), we repeated the fit from 3944 broadly distributed initial parameter sets, including exchanged radius pairs. Every run that yielded nonzero predictions across all measured positions converged to the same model response, up to exchange of the radius labels, while the remaining starts stalled on flat zero-overlap portions of the model with much larger loss values.

For the mirror+pre-collimator scan with 25 points, parameter uncertainties were estimated with a conditional parametric bootstrap \cite{efron_bootstrap_1979}. The mirror-only reference fit was held fixed, the 25 scan coordinates were not resampled, and 1000 pseudo-datasets were generated at the same scan points:
\begin{equation}
y_i^\ast = m_i + \mathcal{N}(0, \sigma_{\mathrm{tot},i}^{2}).
\label{eq:bootstrap_pseudodata}
\end{equation}
Each pseudo-dataset was refitted with the same seven free parameters, including both combined-scan optical axes, and the same parameter bounds. The quoted $1\sigma$ uncertainties are the standard deviations of the resulting parameter distributions. Derived quantities such as $D_{\text{eff}}$, $L/D_{\text{eff}}$, $T_0$, and $\theta_{\text{eff}}$ were recomputed for each bootstrap realization. Exchanging the two radii leaves the predicted transmission unchanged, so their labels were matched to the reported solution before calculating the uncertainties.

\section{Validity of the Honeycomb Geometry Approximation}
\label{sect:appendix_geometry}
We approximated hexagonal apertures as circles with equivalent area and compared this approximation with numerical simulations. In this appendix, $D_{\text{hex}}=0.700$~mm denotes the design hexagonal diameter measured from corner to corner, $D_{\text{eq}}$ denotes the equivalent-area circle diameter used for this shape test, and the fitted aspect ratio in the main text uses the separate fitted diameter $D_{\text{eff}} = r_{\text{in}} + r_{\text{out}}$ from the equivalent-cylinder model.

The corresponding width from flat to flat is $W_{\text{hex}} = (\sqrt{3}/2)D_{\text{hex}}$, so the hexagonal area is
\begin{equation}
A_{\text{hex}} = \frac{\sqrt{3}}{2} W_{\text{hex}}^2 = \frac{3\sqrt{3}}{8} D_{\text{hex}}^2.
\end{equation}
The circle with equivalent area therefore has diameter
\begin{equation}
D_{\text{eq}} = 2\sqrt{\frac{A_{\text{hex}}}{\pi}} \approx 0.637~\text{mm}.
\end{equation}

\begin{figure}[htbp]
    \centering
    \includegraphics[width=0.9\textwidth]{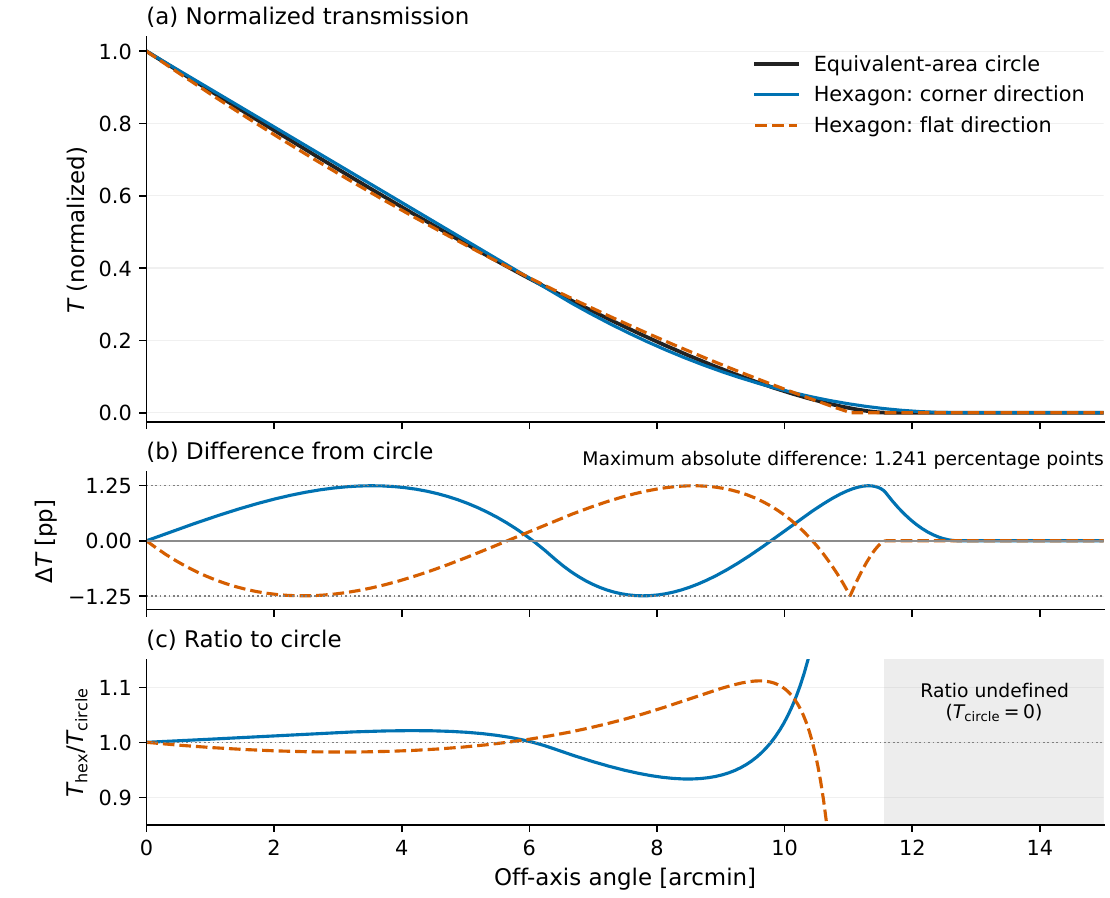}
    \caption{Ideal-aperture comparison for a length of 189~mm, a hexagonal diameter of 0.700~mm from corner to corner, and the equivalent-area circle diameter of 0.637~mm. (a) Normalized transmission curves. (b) Differences from the circle; dotted lines mark $\pm1.25$ percentage points (pp). (c) Ratios to the circle on a linear axis with the vertical viewing range restricted to 0.85--1.15. Curves continue beyond the viewing limits. Ratios are undefined in the shaded region where the circle transmission is zero. The hexagonal displacements follow the corner-to-corner direction (blue solid) and the normal to a flat side (orange dashed).}
    \label{fig:hex_vs_circle}
\end{figure}

Figure~\ref{fig:hex_vs_circle}(a) compares the transmission curves of this equivalent-area circle (matched in on-axis flux) and the ideal hexagon for displacements toward a corner and normal to a flat side. Across both orientations, the maximum absolute difference in normalized transmission is 1.24 percentage points in panel~(b), and panel~(c) shows the corresponding transmission ratios wherever the circle transmission is positive.

Although this ideal-aperture comparison does not test whether refitting the calibration data with a hexagonal model would reduce $\chi^2_{\mathrm{red}}$, the small ($\le 1.24$ percentage points) difference across both tested orientations supports using the simpler equivalent-cylinder model.

\section{Flight Data Processing and Analysis Methods}
\label{sect:appendix_alignment}

\subsection{CMOS--SAAS Pointing Reconstruction and Solar Registration}
\label{sect:appendix_registration}
The CMOS detector provided high-cadence relative pointing information at $\sim$250~Hz \cite{shimizu_cmos_2024}, while the SAAS visible-light sensor, similar to the FOXSI-2 unit \cite{christe_foxsi2_2016}, provided absolute pointing from the solar limb at $\sim$2.2~Hz (determined from the onboard SAAS image timestamps). The two streams were first synchronized using the large Y-direction repointing shift between P0 and P1 and then refined by cross-correlation on a 0.1~s grid. A constant rotation correction of $0.428^{\circ}$ in the sensor frame was applied, after which hybrid fusion with heteroscedastic Gaussian process regression was used to reconstruct a continuous jitter-corrected pointing history. Combining this pointing reconstruction with an absolute registration to a full-field Hinode/XRT \texttt{Al\_poly/Open} image \cite{golub_x-ray_2007} defines the common solar coordinate frame for the observed P0 and P1 event maps.

\subsection{Extraction of Photon Events from the Raw CMOS Frames}
\label{sect:appendix_event_processing}
Following the event-identification framework of Shimizu et al.~\cite{shimizu_cmos_2024}, we extracted the P0 and P1 photon events from raw packet data acquired by the CMOS detector paired with the MSFC optic. Raw frames were synchronized with quick-look timing records, and only frame slices within P0 or P1 were retained. For each retained frame, a local dark image estimated from nearby frames in the same observing mode and with the same frame-index parity was subtracted before event search. Using the readout noise standard deviation $\sigma_{\mathrm{noise}}=2.2$ digital numbers, pixels above $27\sigma_{\mathrm{noise}}$ were selected as incident pixels, and neighboring pixels above $7\sigma_{\mathrm{noise}}$ within a $7\times7$ patch were included as charge-sharing signal. Detector-level validation will be reported separately.

The extracted events were assigned solar coordinates using the CMOS-to-solar registration in Appendix~\ref{sect:appendix_registration} to construct the observed P0 and P1 event maps used in the flight comparison.

\subsection{Mirror and Pre-collimator Axis Inference}
\label{sect:appendix_mirror_axis_score}
To isolate off-axis ghost rays from direct flare and solar-disk emission, we first defined a full comparison region in each pointing and then selected the narrower arc or annular subregions marked by the green outlines in Figure~\ref{fig:flight_mirror_axis_fit_p00_p01}(a) and (b). Relative to the flare centroid, the full comparison region covers the upper-left quadrant in P0 and the lower-left quadrant in P1, where the single-bounce arcs are brightest. From this quadrant, we excluded pixels within 120~arcsec of the flare centroid, applied 80~arcsec horizontal and 60~arcsec vertical margins from the centroid, and required Solar Y $> 450$~arcsec in P0. In P0, where the single-bounce arcs from the two mirror shells are separated, we scored two radial bands at $1190 \pm 90$ and $1390 \pm 90$~arcsec from the flare centroid. In P1, where the shell components merge into one broad lower-left lobe, we used a single annular region ($2170 \le r \le 3600$~arcsec about $(-360,1760)$~arcsec, clipped to the common CMOS field of view). In both periods, the score was evaluated over pixels with positive observed counts within the adopted region.

For each candidate mirror axis, the simulated single-bounce image was projected onto the same solar coordinate grid and normalized within the corresponding mask. We defined
\begin{equation}
\label{eq:flight_overlap}
O_i = \sum_{k \in i} \min \left(\hat{I}^{\mathrm{obs}}_k,\hat{I}^{\mathrm{sim}}_k\right),
\qquad
C_i = \frac{\sum_{k \in i} \hat{I}^{\mathrm{obs}}_k \hat{I}^{\mathrm{sim}}_k}{\sqrt{\sum_{k \in i} \left(\hat{I}^{\mathrm{obs}}_k\right)^2}\sqrt{\sum_{k \in i} \left(\hat{I}^{\mathrm{sim}}_k\right)^2}},
\end{equation}
where $i$ denotes an evaluated region (either a selected band/annular subregion $j$ or the full quadrant region $\mathrm{all}$) and $k$ a pixel within it. The quantities $\hat{I}^{\mathrm{obs}}_k$ and $\hat{I}^{\mathrm{sim}}_k$ are the observed and simulated brightnesses, respectively, normalized to a unit sum within the relevant comparison region. The score thus depends only on the relative morphology within that region. For each adopted band or annular region $j$, we defined
\begin{equation}
\label{eq:flight_score}
\begin{aligned}
 s_j &= 0.7 O_j + 0.3 C_j, \\
 s_{\mathrm{all}} &= 0.7 O_{\mathrm{all}} + 0.3 C_{\mathrm{all}}, \\
 S_{\mathrm{period}} &= 0.85\,H(s_1,\ldots,s_{N_{\mathrm{band}}}) + 0.15\,s_{\mathrm{all}}, \\
 S &= \frac{S_{\mathrm{P0}} + S_{\mathrm{P1}}}{2},
\end{aligned}
\end{equation}
where $H$ denotes the harmonic mean over the adopted band scores. Here, $N_{\mathrm{band}}=2$ for P0 and $N_{\mathrm{band}}=1$ for P1. The weighting emphasizes agreement within the adopted comparison regions while retaining morphology over the full comparison region as a secondary check.

Varying the band-overlap weight over 0.60--0.80 and the harmonic-mean weight over 0.75--0.95 shifted the best-fit position by at most 1.4~arcsec (and left it unchanged over 0.65--0.75 and 0.80--0.90), showing that the inference is insensitive to these weight choices.

\begin{figure}[htbp]
    \centering
    \includegraphics[width=0.85\textwidth]{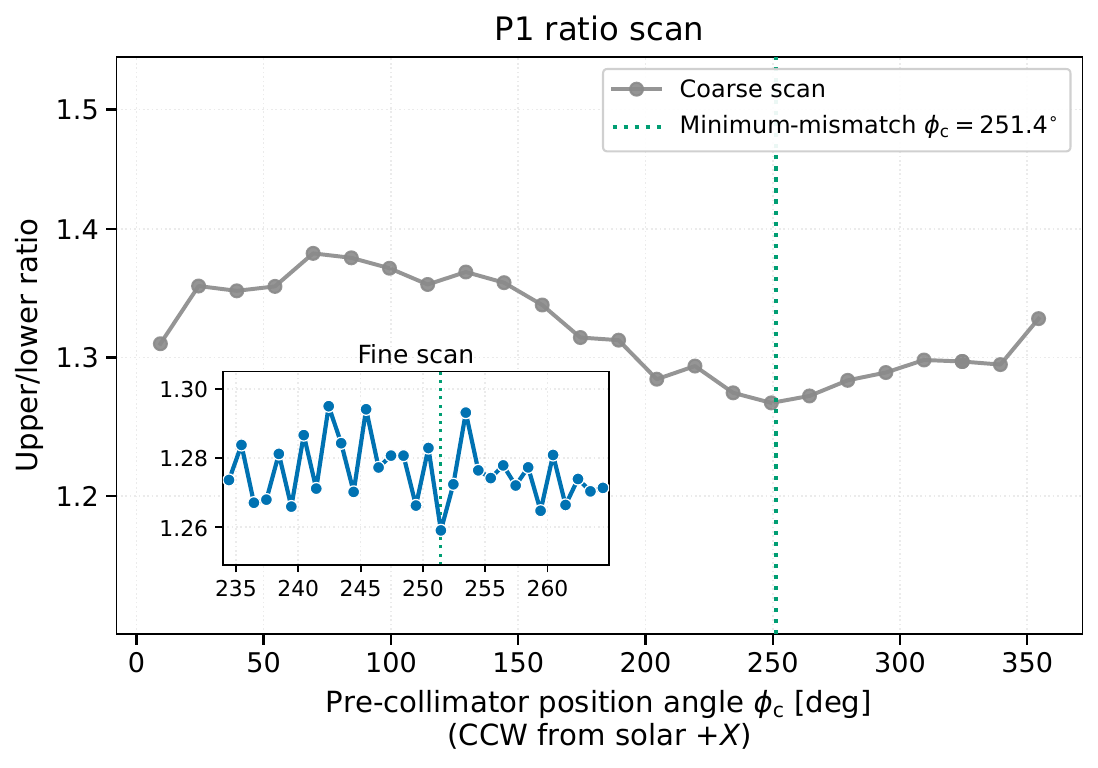}
    \caption{Coarse scan over a full rotation and the subsequent local fine refinement of the P1 upper/lower single-bounce ratio around the branch with the smallest mismatch. The position angle $\phi_{\mathrm{c}}$ is measured counterclockwise from solar $+X$ to the vector from the mirror axis to the pre-collimator axis. The dotted vertical line marks the representative direction at $\phi_{\mathrm{c}}=251.4^{\circ}$, and the inset shows the local fine scan around the adopted branch. The observed ratio, $R_{\mathrm{obs}}=0.3967$, lies below the plotted range.}
    \label{fig:appendix_p1_lobe_ratio_scan}
\end{figure}

Figure~\ref{fig:appendix_p1_lobe_ratio_scan} shows the simulated P1 upper/lower lobe count ratio as a function of $\phi_{\mathrm{c}}$ from the full-rotation scan and local refinement described in Section~\ref{sect:collimator_axis_inference}, with the smallest mismatch at $\phi_{\mathrm{c}}=251.4^{\circ}$.

\subsection{Regional Count-Rate Comparison}
\label{sect:appendix_regional_comparison}
The exclusion mask follows the observed P0 shadow boundary in detector-relative coordinates. When constructing the common comparison domain, we retained only pixels in the event maps whose full areas lie inside both input XRT fields, and extracted counts before the 10~arcsec display binning.

For each comparison cell, a binomial term describes the observed P1 fraction conditional on its total P0+P1 counts, and a second binomial term constrains the model P1 fraction from the Monte Carlo counts. The expected observed P1-to-P0 count odds are the model odds multiplied by $B t_1/t_0$, where the P0 and P1 exposures are $t_0=59.832$~s and $t_1=50.631$~s. We minimized the joint deviance over $B$ and the model cell fractions. These fractions account for template uncertainty, while $B$ remains the only normalization parameter. The models are non-nested, so their deviances are compared directly without converting the difference to a Gaussian significance. The credible intervals in Figure~\ref{fig:flight_regional_response} use Jeffreys priors for the count rates and Monte Carlo probabilities.

\section*{Disclosures}
H.I. and F.Y. are employees of Toray Precision Co., Ltd., which fabricated the pre-collimator evaluated in this study. The authors declare no other financial interests, commercial affiliations, or potential conflicts of interest that could have influenced the objectivity of this research or the writing of this paper.

\section*{Code, Data, and Materials Availability}
The ground calibration measurements and reduced FOXSI-4 flight event data used in this study are not publicly available at the time of submission. The FOXSI-4 flight data are subject to NASA LCAS public release requirements and are expected to be released, together with relevant instrument response information and documentation, through the mission data release, including eventual delivery to NASA SDAC. Until public release, access to unreleased FOXSI-4 flight data and to the ground calibration data used here is governed by the FOXSI-4 collaboration data policy. The ray-tracing calculations use the publicly available \texttt{foxsi-optics-sim} package \cite{christe_foxsi-optics-sim_2019}. Analysis code specific to this study is not currently available for public release.

\acknowledgments
The FOXSI-4 sounding rocket is funded by NASA LCAS grant 80NSSC22K0577. We acknowledge the NSF for its support of space physics at UMN via grants AGS-1429512 and 1752268. This work was supported by the ISAS program for small-scale projects and by JSPS KAKENHI Grant Numbers JP18H03724, JP21H04486, JP21KK0052, JP22H00134. This work was carried out by the joint research program of the Institute for Space-Earth Environmental Research, Nagoya University. The FOXSI team is grateful to the NASA and NSROC teams at WSMR and Wallops, and to the staff of the Poker Flat Research Range and UAF Geophysical Institute, for supporting this mission. The authors acknowledge the contributions of the FOXSI experiment team across the many institutions, areas of expertise, and career levels represented in the project. We thank the FOXSI-4 SAAS team, including D.~Ryan, O.~Romeo, and T.~Ervin, for the SAAS observations. Y.S. acknowledges support from the Junior Fellow Program, run by the National Astronomical Observatory of Japan (NAOJ). This work was partially supported by the Overseas Travel Fund for Students (2023) of the Astronomical Science Program, The Graduate University for Advanced Studies, SOKENDAI. The authors gratefully acknowledge the technical support of the Advanced Technology Center (ATC), NAOJ, including the fabrication of experimental jigs used in this work. OpenAI's ChatGPT and Google's Gemini were used to assist with English-language editing and grammar checking.

\bibliography{report}
\bibliographystyle{spiejour}

\vspace{2ex}\noindent\textbf{Yoshiaki Sato} is a PhD student in the Department of Astronomical Science at the Graduate University for Advanced Studies, SOKENDAI, and at the National Astronomical Observatory of Japan (NAOJ). He received his BS degree in science from Kyoto University in 2022. His research interests include solar physics, solar flares, and X-ray instrumentation.

\vspace{1ex}
\noindent Biographies of the other authors are not available.

\end{document}